\documentclass[aps, pra, twocolumn, floatfix, superscriptaddress, 10pt]{revtex4-2}

\usepackage{graphicx}
\usepackage{amsmath}
\usepackage{amssymb}
\usepackage{nicefrac}
\usepackage{siunitx}
\usepackage[export]{adjustbox}
\usepackage{ragged2e}
\usepackage{multirow}
\usepackage{float}
\usepackage{xspace}
\usepackage[normalem]{ulem}

\usepackage{mathtools}
\usepackage{braket}
\usepackage{soul}
\usepackage{url}       
\usepackage{rotating}
\usepackage[pass]{geometry}
\usepackage[normalem]{ulem}
\usepackage[most]{tcolorbox}
\usepackage[dvipsnames]{xcolor}
\tcbuselibrary{breakable}
\usepackage{hyperref}
\hypersetup{
  colorlinks   = true,
  urlcolor     = MidnightBlue,
  linkcolor    = MidnightBlue,
  citecolor    = Maroon
}

\newtcolorbox{examplebox}{
    breakable,
    colback=blue!4,
    colframe=blue!4,
    boxrule=0pt,
    arc=1mm,
    left=3mm,
    right=3mm,
    top=2mm,
    bottom=2mm,
    before skip=12pt,
    after skip=12pt,
    fontupper=\small
}

\setcitestyle{numbers}

\begin{document}

\title{Parallel embedding for efficient magic in high-rate qLDPC codes}

\author{Friederike Butt}
\email[Email to ]{friederike\_butt@fas.harvard.edu}
\affiliation{Department of Physics and Harvard Quantum Initiative,  Harvard University, Cambridge, MA 02138, United States}

\author{Kaavya Sahay}
\affiliation{Department of Physics  and Harvard Quantum Initiative, Harvard University, Cambridge, MA 02138, United States}
\affiliation{Department of Physics and Research Laboratory of Electronics, Massachusetts Institute of Technology, Cambridge, MA 02139, United States}

\author{Gefen Baranes}
\affiliation{Department of Physics  and Harvard Quantum Initiative, Harvard University, Cambridge, MA 02138, United States}
\affiliation{Department of Physics and Research Laboratory of Electronics, Massachusetts Institute of Technology, Cambridge, MA 02139, United States}

\author{Rohan Mehta}
\affiliation{Department of Physics  and Harvard Quantum Initiative, Harvard University, Cambridge, MA 02138, United States}

\author{Mikhail D. Lukin}
\affiliation{Department of Physics  and Harvard Quantum Initiative, Harvard University, Cambridge, MA 02138, United States}

\date{\today}

\begin{abstract}
High-rate quantum low-density parity-check (qLDPC) codes have the potential to significantly reduce the overhead required to protect quantum information by storing many logical qubits within a single block of physical qubits.
However, performing universal operations on selected logical qubits in these qLDPC codes without losing their encoding advantage is challenging. 
We introduce a new framework for efficient addressable non-Clifford \textit{magic} operations on high-rate codes. 
Our approach is based on \textit{embedding} small codes into larger qLDPC code blocks. 
By first reliably preparing small codes in specific resource states using magic-state cultivation, we can, under certain conditions, assign the qubits of the cultivated small codes to positions in a larger host code, enabling postselected code switching while preserving logical information. 
Selected logical gates on an identical data qLDPC code can then be implemented by transversal entanglement of the host code followed by its measurement. 
We use our approach to design high-fidelity addressable T, $\sqrt{\mathrm{T}}$, CS and CC$Z$ gates on a range of code families including bicycle, tricycle, and ultra-high-rate codes, demonstrating savings of up to a factor of 8 in spacetime volume and up to a factor of 40 in logical error rate compared to state-of-the-art protocols. 
Further, these components can be integrated into arithmetic and quantum-simulation circuits, resulting in significant 
reductions in algorithmic spacetime overhead and accumulated logical error.
Our results establish a new route towards spacetime efficient fault-tolerant quantum computation with high-rate qLDPC codes.
\end{abstract}

\maketitle

\section{Introduction}\label{sec:introduction}

The reliable execution of large-scale quantum algorithms requires protection against errors during both storage and computation. 
Quantum error correction (QEC) addresses this challenge by encoding logical information across multiple physical qubits~\cite{calderbank1996good, steane1996error, gottesman1997stabilizer}.
High-rate quantum low-density parity-check (qLDPC) codes~\cite{mackay2004sparse, tillich2014quantum} form compact quantum storage that can be fault-tolerant (FT) to local errors, and such qLDPC codes have the potential to bring large-scale quantum algorithms within reach of  devices currently under development.
However, implementing logical computation in a manner that retains the efficiency of these high-rate codes is an outstanding challenge at the frontier of quantum science~\cite{yoder2025tour,bhardwaj2026highrateqldpc, zhou2025resouce}. 

In particular, non-Clifford \emph{magic} {operations form a critical ingredient for useful quantum algorithms.
Implementing magic fault-tolerantly typically involves the preparation of magic resource states in dedicated \textit{magic-state factories} }(MSFs)~\cite{bravyi2005universal, xu2026distilling, litinski2019magic, toshio2026starmagic, bravyi2012magic}. 
A logical gate on a high-rate code is typically then implemented by consuming these resource states through \emph{code surgery}~\cite{cohen2022low, williamson2026low, cowtan2024css, swaroop2026universal, ide2025fault, cross2024improved}. 
Both factories and surgery involve substantial overhead in the absence of underlying symmetries~\cite{maskara2026efficient, berent2026liftedsurgery, zhou2026parallelalgebraicsurgery, chang2026constanttimesurgery, xu2025batched, toshio2025practical}, potentially dominating the cost of FT quantum computation as a whole. 

In recently introduced \emph{cultivation} MSFs, one prepares a resource state in a small code, verifies its logical state, and subsequently \emph{escapes} by transferring the magic state to a larger code for storage~\cite{gidney2024magic, chen2025efficient, sahay2026fold, claes2025cultivating}. 
Magic-state cultivation has shown substantial reductions in preparation cost compared to earlier protocols~\cite{gidney2024magic, chen2025efficient, rosenfeld2025magic, chan2026diagnosing, vaknin2025efficient}. 
However, cultivation is bottlenecked by the escape stage: single magic states are escaped into low-rate surface or color codes~\cite{ mehta2026practical, gidney2024magic, sahay2026fold}. Subsequently, each individual magic state must then be transferred to a data qLDPC code by means of relatively costly code surgery~\cite{xu2026distilling, swaroop2026universal}.

\begin{figure*}[!t]
    \centering
    \includegraphics[width=\linewidth]{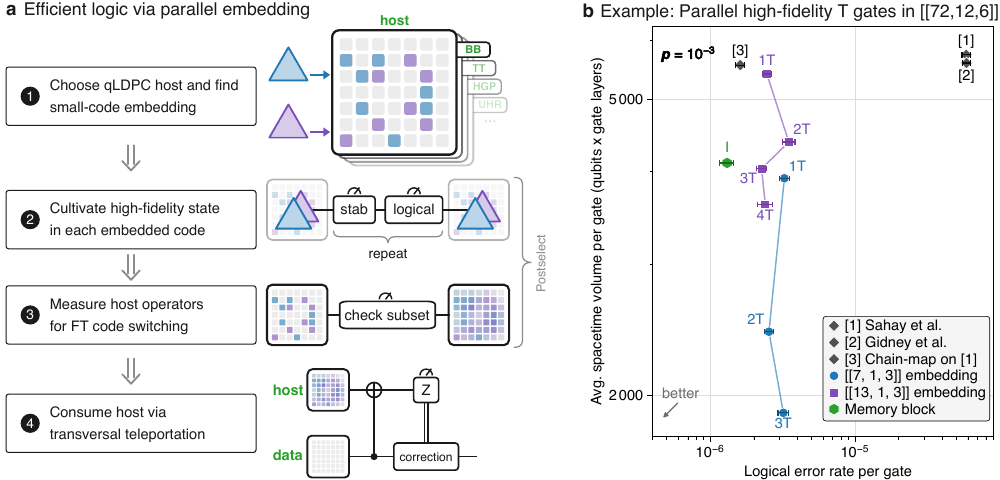}
    \caption{ \textbf{Parallel embedding for efficient logic in high-rate codes.} (a) The complete protocol to perform high-fidelity addressable logical gates on a data qLDPC register by \textit{embedding} small codes in a larger \textit{host} qLDPC code identical to the data register [Sec.~\ref{ssec:e2eemb}]. We can choose from a catalogue of hosts including bivariate bicycle (BB), trivariate tricycle (TT), hypergraph product (HGP), and ultra-high-rate (UHR) codes. 
    For a valid embedding, the logical operators of the embedded and host codes should align, and sufficiently many deterministic detectors should exist to preserve fault distance [Sec.~\ref{sec:embedding_conditions}]. 
    (b) Performance of logical $\overline{\mathrm{T}}$ gates in the $[[72,12,6]]$ (BB72) code. We embed up to three cultivated $[[7,1,3]]$ color codes (blue circles) and four $[[13,1,3]]$ surface codes (purple squares) in one host BB72 [Sec.~\ref{sec:T_in_BB72}], followed by transversal consumption. 
    Numbers beside the points indicate the number of parallel intra-block gates. 
    We compare our approach to state-of-the-art protocols (black diamonds): low-rate magic-state cultivation~\cite{gidney2024magic,sahay2026fold} in a surface~[1] or color code~[2], followed by  code surgery into a data BB72 register for one $\overline{\mathrm{T}}$ gate. 
    In [3], instead of surgery, we transfer a low-rate cultivated state into BB72 using a chain-map entangling gate~\cite{huang2023homomorphic, benhemou2026automated}.
    We additionally show the performance of an equivalent  BB72  memory block (green hexagon) for reference.}
    \label{fig:overview}
\end{figure*}

In this work, we introduce a new method for efficiently implementing addressable  logical operations on arbitrary high-rate qLDPC codes. 
In our protocol, we cultivate resource states in small QEC codes.
We then fault-tolerantly code-switch from the small-code states to a selected high-rate \emph{host} code using novel, compact \emph{embedding} circuits. 
The parallel {embedding} of multiple small codes into one high-rate code allows simultaneous preparation of many high-fidelity states.
We postselect on detectors in the host code and subsequently transversally teleport high-fidelity gates for computation~\cite{gottesman1999quantum}.
An overview of our protocol is illustrated in Fig.~\ref{fig:overview}. 
Our approach substantially outperforms state-of-the-art methods for addressable logical operations in terms of spacetime overhead while reaching logical error rates in the range of $10^{-9}$--$10^{-6}$. 
Importantly, parallel embedding offers a flexible way to apply a range of logical gates in arbitrary high-rate codes. 

This manuscript is structured as follows. 
We start with an overview of the key ideas and results in Sec.~\ref{sec:overview_of_results}. 
In Sec.~\ref{sec:embedding}, we detail conditions that need to be satisfied in order to find a valid embedding of small codes in a larger host code, and provide explicit examples. In Sec.~\ref{sec:results}, we first analyze the performance of non-Clifford T gates using our method on bivariate bicycle codes. We subsequently extend our numerical simulations to a variety of logical gates, different classes of host codes, and higher embedded-code distances. We conclude in Sec.~\ref{sec:disccussion} with a discussion of the performance of logical primitives.

\section{Summary of key concepts}\label{sec:overview_of_results}

The key idea of this work is code \textit{embedding}, which we illustrate in Fig.~\ref{fig:overview}(a). After cultivating several magic states in parallel in small codes, embedding allows us to transfer these codes simultaneously into high-rate codes with a shallow, distance-preserving circuit. Because both the small-code cultivation and embedding circuits are highly compact, we demonstrate that high-fidelity magic states can be prepared efficiently with moderate post-selection in a range of high-rate codes.
Figure~\ref{fig:overview}(b) shows that these protocols can be very efficient, outperforming existing state-of-the-art alternatives.

Finding viable embeddings is the key component that enables our efficient gate implementation on high-rate codes. 
A valid embedding preserves logical information and, crucially, 
provides sufficient error-detection mechanisms to identify local physical-qubit errors. 
Specifically, small codes are assigned to physical qubit locations in the larger host code. The remaining host qubits are initialized in carefully chosen bases that include product states and physical Bell pairs. 
Importantly, these location and basis assignments are designed such that all operators of the initial small codes are in the host and initialization stabilizer group, enabling logical state transfer between the small and host codes. We call this process {\it logical alignment}.

\begin{figure*}[!tb]
    \centering
    \includegraphics[width=\linewidth]{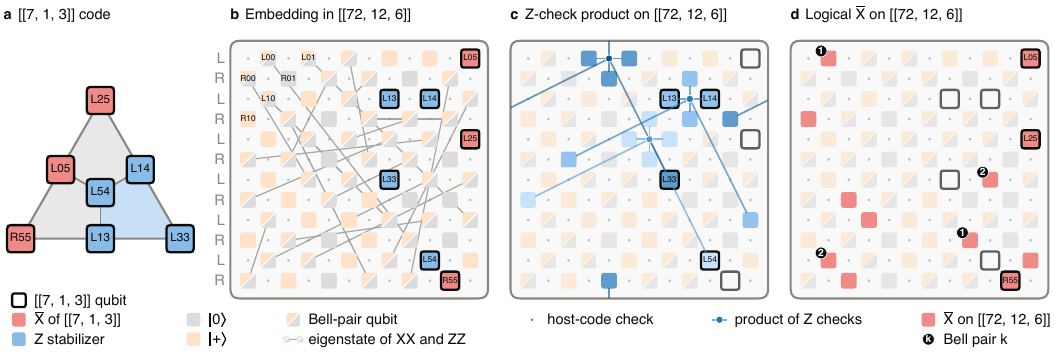}
        \caption{\justifying \textbf{Embedding a $[[7, 1, 3]]$ code in the host $[[72, 12, 6]]$ bivariate bicycle code.} 
        (a) The seven qubits (black outlines) of the $[[7, 1, 3]]$ code are (b) embedded in the 72-qubit BB72 lattice.
        Each data qubit is labeled by its set and grid coordinates, L$ij$ or R$ij$. 
        Of the remaining 65 qubits, 15 are prepared in $|+\rangle$ (light orange), 10 in $|0\rangle$ (light gray), and 20 in Bell pairs $(|00\rangle+|11\rangle)/\sqrt{2}$ (orange-gray). Gray dots correspond to stabilizer checks. 
        (c) A $Z$ stabilizer of $[[7, 1, 3]]$ (blue) extended on the host lattice has support on qubits in $\ket{0}$ and Bell pairs. The illustrated example corresponds to a product of three BB72 $Z$ checks. 
        (d) A logical $\overline{X}$ of the $[[7,1,3]]$ code (red) extended on the BB72 lattice has support only on qubits in $|+\rangle$ and two Bell pairs. The extended logical operator does not need to be a minimum-weight representative. }
    \label{fig:embedding_explanation}
\end{figure*}

Previous work~\cite{higgott2021,tsai2026unitary, claes2026lowerdepthlocalencoding, daguerre2025switching, kanomata2026twolayer} has used similar principles to extend the support of smaller codes into larger codes. 
For instance, Refs.~\cite{daguerre2025experimental,daguerre2025switching} explore transferring logical information between the 2D $[[7, 1, 3]]$ code and its 3D counterpart using appropriate initialization of the extra qubits.
Here, we generalize this concept across qLDPC code families. The resulting construction is the FT extension of simultaneous state injection into qLDPC codes~\cite{liu2026situ}, which can be viewed as the embedding of trivial physical-qubit codes into host lattices. 
We further constrain the location and basis assignments to enable detection of contagious errors~\cite{yoder2016universal} and allow transversal teleportation, formalized in Sec.~\ref{sec:embedding_conditions}.
As an example, Fig.~\ref{fig:embedding_explanation} shows a $[[7, 1, 3]]$ color code embedded in a  $[[72, 12, 6]]$ bivariate bicycle code.

The complete procedure for implementing a logical gate via embedding is as follows: we first prepare high-fidelity resource states in small codes by means of cultivation, detailed in Fig.~\ref{fig:high_level_scheme_cultivation} for the above example.
The cultivated resource states are then embedded in the host code, which corresponds to assigning the physical qubits of the small code to qubit sites in the larger host lattice. 
Subsequently, we measure the checks of the host code to complete the transfer of the logical state into the host code. 
During host-code operator measurement, we postselect on any detected error in order to maintain low logical error rates, as illustrated in Fig.~\ref{fig:high_level_scheme_escape}.
Our design framework offers significant flexibility in choice of the host code, as illustrated in Fig.~\ref{fig:overview}: we can prepare the magic states in the same QEC code as employed elsewhere in the quantum computer. 
Moreover, we can addressably populate the logical qubits of the host code with magic states. 
Both of these features simplify the process of consuming the magic resources: in our final step, each gate can be realized through transversal teleportation of the host, removing the overhead of code surgery entirely.

Our method extends to a range of logical gates: embedding does not depend on the specific state of the small codes, and is not limited to specific subclasses of host qLDPC codes. 
To demonstrate these features, we apply our method to implement a variety of non-Clifford gates in a range of high-rate qLDPC codes, including bivariate bicycle, quadcycle, hypergraph product, and ultra-high-rate pair-partition codes, shown in Fig.~\ref{fig:more_gates_and_codes}.
We extend our approach to higher-distance embedded codes to reach lower logical error rates in Fig.~\ref{fig:higher_distance}.

\section{Embedding quantum codes}\label{sec:embedding}

In this section, we discuss how small codes can be embedded in a larger host qLDPC code while preserving logical information and fault tolerance. 
Essentially, an embedding of a small code in a larger host qLDPC register allows us to effectively cultivate in the small code before directly code switching to the high-rate host through stabilizer measurements.
We first briefly review qLDPC constructions and logic.

qLDPC codes are stabilizer codes with sparse error checks~\cite{mackay2004sparse, breuckmann2021quantum, tillich2014quantum}, which typically rely on non-local connectivity. 
An $[[n,k,d]]$ code encodes $k$ logical qubits in $n$ physical qubits at encoding rate $r=k/n$ with distance $d$, given by the minimum weight of a nontrivial logical Pauli operator. 
We will use the $[[72,12,6]]$ bivariate bicycle (BB) code, termed BB72, as a representative qLDPC code instance used to explain the embedding process in shaded boxes. 
Further notation and details on qLDPC codes are given in App.~\ref{app:qldpc_background}. 

\begin{examplebox}
\textbf{Box 1: the $[[72,12,6]]$ BB72 code}, shown in Fig.~\ref{fig:embedding_explanation}, is defined by lattice parameters $\ell=m=6$ and polynomials~\cite{yoder2025tour, liang2025selfdual} $
    a(x,y)= 1 + x + x^{-1}y^3,\quad
    b(x,y)= 1 + y + y^{-1}x^3$. 
The polynomials $(a,b)$ respectively specify the support of $X$ checks on two grids of qubits $(L,R)$; $Z$ checks have qubit support on $(b^{-1}, a^{-1})$. The variables $x$ and $y$ represent displacements along the two grid directions. 
For example, the $Z$ check $(i, j) = (1, 4)$ of the BB72 code, shown explicitly in Fig.~\ref{fig:embedding_explanation}, acts on qubits
\begin{align}
R &: (i,j),\,(i-1,j),\,(i+1,j-3) = (1, 4), (0, 4), (2, 1), \nonumber\\
L &: (i,j),\,(i,j-1),\,(i-3,j+1) = (1, 4), (1, 3), (4, 5), \nonumber
\end{align}
with all coordinates taken modulo six.\end{examplebox}

qLDPC logical operations must be implemented with low overhead to retain their encoding advantages. 
Code surgery~\cite{cohen2022low, yoder2025tour, williamson2026low, cowtan2024css, swaroop2026universal, ide2025fault, cross2024improved}, the standard approach to qLDPC logic, requires an auxiliary qubit system and typically uses $d$ syndrome-extraction rounds, thus incurring both qubit and time overhead. 
Proposals for code \textit{switching} between specific qLDPC code families using stabilizer measurements similarly have high associated overhead~\cite{li2025transversal, tan2025single, golowich2025constant, menon2026single, xu2025batched}. 
Transversal gates and code automorphisms are alternative low-overhead strategies, and use only permutations and a bounded number of local gates on physical qubits~\cite{shor1996fault, bravyi2024high}.
However, the achievable transversal and automorphism-based gate set is fundamentally limited and cannot generate arbitrary logic~\cite{eastin2009restrictions, koh2026achieving, koh2026phantom,old2025addressable}.

Our work selectively combines the strategies of cultivation, code switching, and global transversal entanglement to achieve efficient addressable logic. 
Essentially, we cultivate in small embedded code(s), code-switch to a high-rate host code with postselection, and then transversally teleport to an identical data qLDPC register.
A key requirement for our scheme is finding a suitable embedding of small codes in a high-rate host.

\subsection{Embedding small codes in a host lattice}\label{sec:embedding_conditions}

We consider a high-distance host qLDPC code $\mathcal{C}_{\mathrm{host}}$ with stabilizer group $\mathcal{S}_{\mathrm{host}}$ defined on physical qubit set $\mathcal{Q}_{\mathrm{host}}$.
We then take a set of small resource codes $\{\mathcal{C}_{\mathrm{emb}}\}$ with stabilizer group $\mathcal{S}_{\mathrm{emb}}$ defined on qubit set \hbox{$\mathcal{Q}_{\mathrm{emb}} \subset \mathcal{Q}_{\mathrm{host}}$}. 
An embedding of the codes $\{\mathcal{C}_{\mathrm{emb}}\}$ into $\mathcal{C}_{\mathrm{host}}$ corresponds to the assignment of qubits in
$\{\mathcal{C}_{\mathrm{emb}}\}$ to sites in the larger host lattice, and the initial physical-qubit state preparation of all remaining host qubits $\mathcal{Q}_{\mathrm{host}} \setminus \mathcal{Q}_{\mathrm{emb}}$.

Three key requirements must be satisfied to create a valid embedding of $\{\mathcal{C}_{\mathrm{emb}}\}$  in  $\mathcal{C}_{\mathrm{host}}$:

\textit{1. Logical alignment.}
First, the logical operators of $\{\mathcal{C}_{\mathrm{emb}}\}$ within the larger lattice must \emph{align} with logical operators of the host code.
Specifically, we demand that the logical Pauli operators of $\{\mathcal{C}_{\mathrm{emb}}\}$ map to logical operators in $\mathcal{C}_{\mathrm{host}}$.
These logical operators in the host lattice must completely overlap with the support of a representative of the corresponding logical operators in $\mathcal{Q}_{\mathrm{emb}}$; however, note that they also extend beyond $\mathcal{Q}_{\mathrm{emb}}$. 
$\mathcal{C}_{\mathrm{host}}$ also has remaining unmapped logical operators. In a valid embedding, these logical \emph{spectator} qubits must act trivially on $\{\mathcal{C}_{\mathrm{emb}}\}$.
In order to achieve this, the spectator qubits must have either no support on the region $\mathcal{Q}_{\mathrm{emb}}$ or overlap with a stabilizer element in $\mathcal{S}_{\mathrm{emb}}$. 

As we will explain, we wish to initialize the spectator qubits in $|\overline{+}\rangle$.
On the qubit set $\mathcal{Q}_{\mathrm{host}} \setminus \mathcal{Q}_{\mathrm{emb}}$, any mapped or spectator $\overline{X}$ logical operator must only have support on  physical qubits in $|+\rangle$, complete Bell pairs $(|00\rangle + |11\rangle)/\sqrt{2}$ or on all three qubits making up an equivalent weight-3 GHZ state.
This ensures that each operator $\overline{X}$ is preserved. 
Analogously, any mapped logical operator $\overline{Z}$ outside the region $\mathcal{Q}_{\mathrm{emb}}$ must only have support on physical qubits in $|0\rangle$, on Bell pairs $(|00\rangle + |11\rangle)/\sqrt{2}$, and so on, such that the mapped logical operators $\overline{Z}$ are preserved. 
When searching for an embedding, we first restrict physical qubits outside $\mathcal{Q}_{\mathrm{emb}}$ to be in product states $|0\rangle, |+\rangle$. If no embedding is found, we allow the preparation of $\mathcal{Q}_{\mathrm{host}} \setminus \mathcal{Q}_{\mathrm{emb}}$ in Bell pairs $(|00\rangle + |11\rangle)/\sqrt{2}$, and subsequently of weight-3 GHZ states. 
Note that the mapped and spectator logical representatives in the host do not need to be minimum-weight. 
Logical alignment, which ensures continuity of logical information between the embedded and host codes, constrains possible embeddings. 
Note that achieving logical alignment does not yet define a code state of the host code, but rather an incomplete gauge fixing. 

\begin{figure*}[!t]
    \centering
    \includegraphics[width=\linewidth]{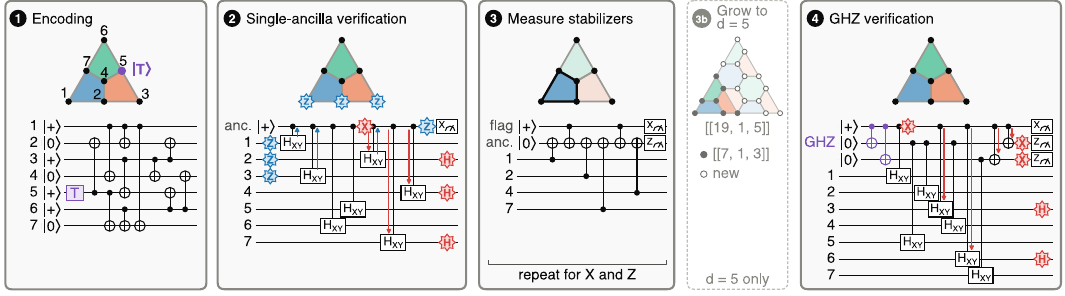}
    \caption{\justifying \textbf{Cultivating a magic state in a color code.} We start by encoding $|\overline{\mathrm{T}}\rangle = (|\overline{0}\rangle + e^{i \pi / 4} |\overline{1}\rangle)/\sqrt{2}$ non-fault-tolerantly in a $[[7, 1, 3]]$ code~\cite{goto2016minimizing, chamberland2019fault, postler2022demonstration}. The prepared state $|\overline{\mathrm{T}}\rangle$ is a $+1$ eigenstate of $\overline{\mathrm{H}}_{XY}$, which is transversal in the $[[7, 1, 3]]$ code. The $\overline{\mathrm{H}}_{XY}$ measurement in step 2 detects logical errors on the data qubits, such as the illustrated blue $\overline Z$ error. If an error is detected, the shot is discarded.
    An $X$-type error (red) on an auxiliary qubit can propagate to multiple data qubits but is detected in stage 3. In step 3, we measure the stabilizers of the $[[7, 1, 3]]$ code to detect weight-1 and weight-2 errors. 
    For higher-distance instances, we next grow the color-code distance to five by measuring the stabilizers of the larger code. 
    Finally, we repeat state verification with a GHZ ancilla  to maintain fault distance. 
    The distance-five instance makes use of a 5-qubit GHZ state as in previous works~\cite{gidney2024magic, sahay2026fold}. 
    }
    \label{fig:high_level_scheme_cultivation}
\end{figure*}

\begin{examplebox}
\textbf{Box 2: $\mathcal{C}_{\mathrm{emb}} = \{[[7, 1, 3]]\}$} and $\mathcal{C}_{\mathrm{host}} = [[72, 12, 6]]$ (BB72), shown in Fig.~\ref{fig:embedding_explanation}. 
After embedding, the qubits of the $[[7, 1, 3]]$ code occupy seven sites in the larger 72-qubit lattice. Of the remaining $65$ physical qubits, 15 are prepared in $|+\rangle$, 10 in $|0\rangle$, and the final 40 qubits are prepared in 20 Bell pairs. 
The logical $\overline X$ operator of $[[7, 1, 3]]$, embedded in the BB72 lattice, maps to a logical qubit of the BB72 code, highlighted in red, preserving the logical information. 
The remaining eleven logical spectator qubits of BB72 are prepared in $\ket{\overline +}$: the $\overline{X}$ of a logical spectator qubit of BB72 can only have support on physical qubits in $|+\rangle$ or on Bell pairs $(|00\rangle + |11\rangle)/\sqrt{2}$. 
The support of these logical spectator qubits on the $[[7, 1, 3]]$  qubits is therefore either none or a $[[7, 1, 3]]$ stabilizer. 
\end{examplebox}

\textit{2. Preserving embedded code $\mathcal{S}_{\mathrm{emb}}$. }
After cultivating in the embedded codes, we escape into a code state of the host code $\mathcal{C}_{\mathrm{host}}$ by measuring host-code stabilizers. 
The second condition for finding a valid embedding is that the embedded codes' stabilizer group $\mathcal{S}_{\mathrm{emb}}$ has to be preserved through this code-switch.
In other words, we require that the entire stabilizer group of $\mathcal{C}_{\mathrm{emb}}$ is contained in the instantaneous stabilizer group of $\mathcal{C}_{\mathrm{host}}$ when  initializing $\mathcal{Q}_{\mathrm{host}} \setminus \mathcal{Q}_{\mathrm{emb}}$ in the correct qubit bases.
The remaining independent stabilizer checks of $\mathcal{C}_{\mathrm{host}}$ may give random outcomes.
Measurement of the host stabilizers effectively changes the underlying encoding to the host-code encoding, gauge fixing the state into $\mathcal{C}_{\mathrm{host}}$.

\textit{3. Fault distance preservation.}
The first two conditions only ensure a valid embedding by preserving logical operators and stabilizers of $\{\mathcal{C}_{\mathrm{emb}}\}$ through escape. However, it does not guarantee the \textit{fault distance},~i.e. the minimum number of faults that lead to a logical Pauli error.
We can maintain fault distance by using additional \emph{escape detectors}, which are stabilizers that give deterministic $+1$ outcomes in the fault-free case for both the embedded code $\mathcal{C}_{\mathrm{emb}}$ and the target host code $\mathcal{C}_{\mathrm{host}}$. 
Condition 2 ensures that the escape detectors include the embedded-code stabilizers.
In addition, the set of escape detectors contains certain host-code operators that are preserved in the embedding process; these may include stabilizers and spectator logical operators. 
The escape detectors identify all faults of weight up to $d_f -1$ in the larger lattice.

\begin{examplebox}
\textbf{Box 3: For $[[7, 1, 3]]$ embedded in BB72,} shown in Fig.~\ref{fig:embedding_explanation}, all six stabilizer generators of $[[7, 1, 3]]$ are preserved. 
A $[[7, 1, 3]]$  $X$ stabilizer together with a set of physical qubits in the 72-qubit lattice in $|+\rangle$ or in $(|00\rangle + |11\rangle)/\sqrt{2}$ corresponds to the support of a stabilizer of BB72. 
This BB72 stabilizer does not need to be a minimum-weight generator but can correspond to any BB72 stabilizer element. Analogously, the $Z$ stabilizers of the $[[7, 1, 3]]$ code, together with qubits in $|0\rangle$ or in $(|00\rangle + |11\rangle)/\sqrt{2}$, correspond to the support of BB72 $Z$ stabilizers. 
Three additional $\mathcal{C}_{\mathrm{host}}$ stabilizers in addition to the six  $[[7, 1, 3]]$ stabilizers are preserved, for a total of nine escape detectors. 
These nine detectors are sufficient to detect any two faults leading to a logical error on the support of the logical Pauli operators of the $[[7, 1, 3]]$ code extended on the larger lattice. 
\end{examplebox}

\begin{figure*}[!t]
    \centering
    \includegraphics[width=\linewidth]{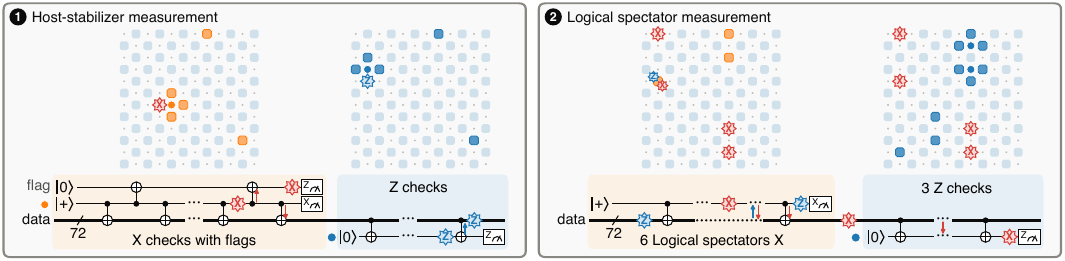}
    \caption{\justifying \textbf{Fault-distance-preserving escape into $[[72, 12, 6]]$ for an embedded $[[7, 1, 3]]$.} 
    After successful preparation of magic states in $[[7, 1, 3]]$, we initialize the remaining $65$ qubits as in Fig.~\ref{fig:embedding_explanation}. We \textit{escape} into the $[[72, 12, 6]]$ code by measuring all its independent stabilizer generators once. We use flag qubits~\cite{chao2018quantum} for $X$ stabilizer measurements. 
    No flags are needed for $Z$ stabilizer measurements to maintain fault distance $d_f = 3$: A $Z$ error on an auxiliary check qubit may propagate onto data qubits, but is detected by subsequent measurements. 
    We postselect on the subset of deterministic detectors and any raised flag. 
    We further measure a subset of spectator logical $X$ operators using single ancillae to verify the preparation of logical spectators in $|\overline{+}\rangle$. 
    Finally, we perform a set of $Z$ stabilizer measurements chosen to detect contagious errors from the logical spectator measurements, shown in red. 
    Similar to earlier stages, postselection is performed on all deterministic measurements.
}\label{fig:high_level_scheme_escape}
\end{figure*}

The above Conditions 1, 2, and 3 allow us to clearly lay out the embedding procedure: given a desired $\mathcal{C}_{\mathrm{host}}+\{\mathcal{C}_{\mathrm{emb}}\}$, we  define a series of constraints. 
Candidate solutions are obtained by searching within this constrained space at the code-capacity level. 
These candidates are subsequently tested and iterated at the circuit-level by full enumeration of faults.
Further details on finding embeddings are provided in App.~\ref{app:finding_embeddings}.

\subsection{Efficient logic via embedding}\label{ssec:e2eemb}

We now  describe the complete protocol 
for realizing efficient and addressable logic in high-rate qLDPC codes by embedding quantum codes.
Our protocol can broadly be divided into four stages:

\textit{1. Choose a valid $\mathcal{C}_{\mathrm{host}}+\{\mathcal{C}_{\mathrm{emb}}\}$ embedding with spectator qubits in $\ket{\overline{+}}$.}

\textit{2. Cultivate magic in $\{\mathcal{C}_{\mathrm{emb}}\}$.}

\textit{3. Postselect on measurements of deterministic $\mathcal{C}_{\mathrm{host}}$ stabilizers and spectator qubits.}

\textit{4. Consume $\mathcal{C}_{\mathrm{host}}$ via transversal teleportation to a data qLDPC code.}

These four steps are summarized in Fig.~\ref{fig:overview}(a).
We have described \textit{Step 1} in Sec.~\ref{sec:embedding_conditions} and have already referred to \textit{cultivation}, mentioned in \textit{Step 2}, in Sec.~\ref{sec:introduction}. We now provide further detail on what Step 2 entails. 
Essentially, we choose $\{\mathcal{C}_{\mathrm{emb}}\}$ such that each individual code ${\mathcal{C}_{\mathrm{emb},i}}$ of distance $d_i$ supports a transversal or fold-transversal logical operator $\overline{O}_i$ of interest.
We initialize ${\mathcal{C}_{\mathrm{emb},i}}$ into $\ket{\overline O_i}$, the $+1$ eigenstate of $\overline{O}_i$, and then perform $\sim d_i$ rounds of logical and stabilizer measurements on each ${\mathcal{C}_{\mathrm{emb},i}}$. We discard each state on detection of any internal errors.
Cultivation ensures state preparation of $\ket{\overline O_i}$ in ${\mathcal{C}_{\mathrm{emb},i}}$ with a fault distance of $d_f = d_{i}$.
Cultivation MSFs complement magic-state distillation, which generally incurs higher overhead~\cite{litinski2019magic, xu2026distilling}.

\begin{examplebox}
\textbf{Box 4: $|\overline{\mathrm{T}}\rangle$ cultivation in $[[7, 1, 3]]$~\cite{goto2016minimizing, chamberland2019fault, postler2022demonstration}}, shown in Fig.~\ref{fig:high_level_scheme_cultivation}.
We first encode $|\overline{\mathrm{T}}\rangle = (|\overline{0}\rangle + e^{i \pi / 4} |\overline{1}\rangle)/\sqrt{2}$ non-fault-tolerantly in the seven-qubit color code.
Next, we verify the prepared state by measuring the logical Clifford observable $\overline{\mathrm{H}}_{XY} = (\overline{X} + \overline{Y})/\sqrt{2} $, which is transversal on $[[7, 1, 3]]$. 
In the fault-free case, this measurement deterministically yields a $+1$ outcome, since $|\overline{\mathrm{T}}\rangle$ is a $+1$ eigenstate of $\overline{\mathrm{H}}_{XY}$. 
This verification step uses a single physical auxiliary qubit to measure the transversal operator. 
Transversal verification is followed by measurements of all six color-code stabilizer generators. Next, a second verification consisting of another measurement of $\overline{\mathrm{H}}_{XY}$ is performed using an auxiliary three-qubit GHZ state, which flags faults on the ancillae that could propagate to several data qubits.
The stabilizer measurements detect weight-1 and weight-2 errors that map the encoded state outside the codespace, while the repeated logical $\overline{\mathrm{H}}_{XY}$ measurement verifies the absence of logical errors. 
Whenever an error is detected, we discard the respective shot and start from the beginning. 
\end{examplebox}

In order to describe \textit{Step 3} of the embedding process, we first justify our choice of initializing the spectator qubits in $\ket{\overline{+}}$ by skipping ahead to \textit{Step 4}.
Essentially, our scheme is designed such that the host code encodes $\bigotimes_{i\in\mathrm{mapped}} \ket{\overline O_i}\bigotimes_{\mathrm{spectator}} \ket{\overline{+}}$.
In \textit{Step 4} of our protocol, the host code is consumed using a transversal $\overline{\mathrm{CNOT}}$. The host block holding the resource state acts as a target and an identical qLDPC code block used as the data register in a larger quantum algorithm acts as a control. 
Preparation of spectator qubits in $\ket{\overline{+}}$ ensures that logical spectator qubits of the host block act trivially on the data-qubit register when applying the $\overline{\mathrm{CNOT}}$.
Our scheme thus realizes $\bigotimes_{i=\mathrm{mapped}} \overline O_i$ on the data qLDPC block.

Overall fault distance must be preserved for both the mapped and logical spectator qubits throughout the protocol, including the transversal teleportation step. 
Moving back to \textit{Step 3}, by choosing the initial embedding such that the logical $\overline{X}$ operators of the spectator qubits have support on either physical qubits in $|+\rangle$, on Bell pairs, on three qubits making up a GHZ state, or on stabilizers of the embedded code, the host code is already in a $+1$ eigenstate of every logical spectator operator $\overline{X}_\mathrm{spec}^j$. 
These operators can be used as additional deterministic checks during escape to increase fault distance.
Thus, we measure a subset of logical spectator $\overline{X}_\mathrm{spec}$ operators non-destructively with small auxiliary states. 
Further, we can add extra stabilizer measurements in order to detect prior contagious errors within the logical circuit.
We design the circuits for measuring the logical spectator and stabilizer subsets of the host code such that any fault combination of weight smaller than the fault distance is detected by one of the measurements and discarded \emph{before} the final transfer into the data qLDPC register~\cite{menon2026single}. 
This ensures fault-distance preservation.

\begin{examplebox}
    \textbf{Box 5: $T_1 \bigotimes_{j=2}^{12} I_j$ on BB72 via embedding}. 
    After successful $\ket{\overline{\mathrm{T}}}$ cultivation in a $[[7, 1, 3]]$ code (Box 4),  we embed the small code into a host BB72 (Box 2). As described above, this initialization preserves the logical information of the $[[7, 1, 3]]$ code and fixes all eleven logical spectator qubits of the host BB72 in $|\overline{+}\rangle$.
    To escape to the host BB72 code, we measure all 60 independent BB72 stabilizer generators once. Here, to measure $X$ stabilizers, we use flag qubits to herald contagious errors~\cite{chao2018quantum} as illustrated in Fig.~\ref{fig:high_level_scheme_escape}.
    No flag qubits are needed for the $Z$ stabilizer measurements at this step because resultant contagious errors are detected later in the protocol. The nine deterministic escape detectors identify errors  on the mapped logical qubit during escape.
    Additional verification is required to maintain fault distance on the logical spectator qubits. 
    We therefore measure a subset of the spectator logical $X$ operators non-destructively, each with a single physical auxiliary qubit. 
    These measurements are followed by selected BB72 $Z$ checks that detect contagious errors.
    All deterministic detectors above are used to postselect the host code.
    Our scheme preserves fault distance $d_f = 3$ on any logical qubit in the data-qubit register.
    We finally consume the host code using a transversal $\overline{\mathrm{CNOT}}$ controlled on the BB72 data register and targeted to the host block. 
    The subsequent destructive $Z$-basis measurement of the host block supplies the logical outcome needed for the conditional Clifford correction on the selected data block.
    We then perform $d_f$ rounds of syndrome extraction on the data BB72 register. 
    As desired, the full protocol implements a logical $\overline{\mathrm{T}}$ gate on one logical qubit encoded in the BB72 code.  
\end{examplebox}

Our scheme straightforwardly applies to parallel preparation of multiple magic states in one host code. 
Finding an embedding that satisfies the conditions discussed above becomes increasingly challenging as more copies are embedded in a single host, since the number of stabilizers available for error detection decreases with each additional embedded copy.

Our approach further works for different embedded codes. 
The $[[7,1,3]]$ code discussed thus far has a transversal implementation of the logical Clifford operator $\overline{\mathrm{H}}_{XY}=(\overline{X}+\overline{Y})/\sqrt{2}$. The measurement of this transversal operator verifies its $+1$ eigenstate. 
The $[[13,1,3]]$ unrotated surface code supports the same logical verification through a fold-transversal implementation of $\overline{\mathrm{H}}_{XY}$. This operator is implemented by single-qubit gates along a diagonal of the patch and controlled-$Z$ gates between qubits at mirror-symmetric positions on opposite sides of that diagonal~\cite{sahay2026fold}.
We provide summaries of several embeddings in App.~\ref{app:embedding_illustrations}.

\section{Results}\label{sec:results}

We perform circuit-level simulations of all protocols and benchmarks. 
We use a noise model where each component in the circuit introduces an error with the same physical error rate $p$.
Note that this convention diverges slightly from prior works~\cite{gidney2024magic, sahay2026fold, mehta2026practical, menon2026single}, which include idling errors, but can introduce differences in simulated performance~\cite{sahay2026fold}. 
The full simulated protocol includes cultivation in the embedded code(s), escape into the host lattice, consumption of the respective host state via transversal teleportation, and $d_f$ noisy rounds of stabilizer extraction on the final data qLDPC register, as shown in Fig.~\ref{fig:overview}. 
Syndrome extraction circuits are constructed using methods described in Ref.~\cite{tan26syndrome}. 
We conduct Monte Carlo sampling of the full protocol with noiseless measurement of the final state used to evaluate logical status. 
A most-likely-error (MLE) decoder uses only the intermediate noisy measurement records to select the most probable logical correction, as detailed in App.~\ref{app:ml_decoding}.

We evaluate our protocol on two metrics: logical error rate (LER) and spacetime cost. 
We evaluate these quantities at distinct \textit{termination} stages: after successful escape into the host code, after transversal teleportation, or after the $d_f$ rounds on the data register. 
For each termination stage, we determine spacetime cost by calculating the total number of qubits used in each gate layer of the circuit until the termination point. 
Specifically, we calculate the cost as the average spacetime volume~\cite{sahay2026fold, gidney2024magic, litinski2019magic}
\begin{equation}
    \text{cost}
    = \frac{\text{mean spacetime volume per attempt}}
    {\text{acceptance rate}\times\text{\# resource states}}.
\end{equation}
The mean volume per attempt averages over all accepted and discarded attempts. A discarded attempt is charged up to its first failed postselected check~\cite{gidney2024magic, sahay2026fold}. The number of resource states counts the states that one accepted run produces.
We use only the noisy syndrome data available until the termination point to postselect and determine the LER at each stage.

The primary data point  we choose to report is the LER for the full scheme, i.e. after $d_f$ rounds on the data block and the spacetime volume after gate teleportation. 
This is kept consistent across all compared MSF schemes, including the benchmarks based on Refs.~\cite{sahay2026fold, gidney2024magic, menon2026single}. 
Our choice allows us to highlight the spacetime volume of the gate itself (distinct from memory), while simultaneously examining the LER in practice.
In simulation, we use Clifford stand-ins as detailed and justified in App.~\ref{app:simulation_non_Cliffords}. For example, the controlled-$H_{XY}$ in the small-code verification is replaced by a controlled-$Y$ operation.
We additionally establish lower bounds on the fault distance $d_f$ of each protocol by enumerating fault combinations and propagating their errors through the circuit with partly non-Clifford simulations using a hand-off method, detailed in App.~\ref{app:simulation_non_Cliffords}. 
We verify the fault distance of all logical qubits, including idling logical spectator qubits in both the host and the target data register. 
Further details on the simulation techniques and noise model are in App.~\ref{app:numerical_methods}.

\begin{figure*}[!tb]
    \centering
    \includegraphics[width=\linewidth]{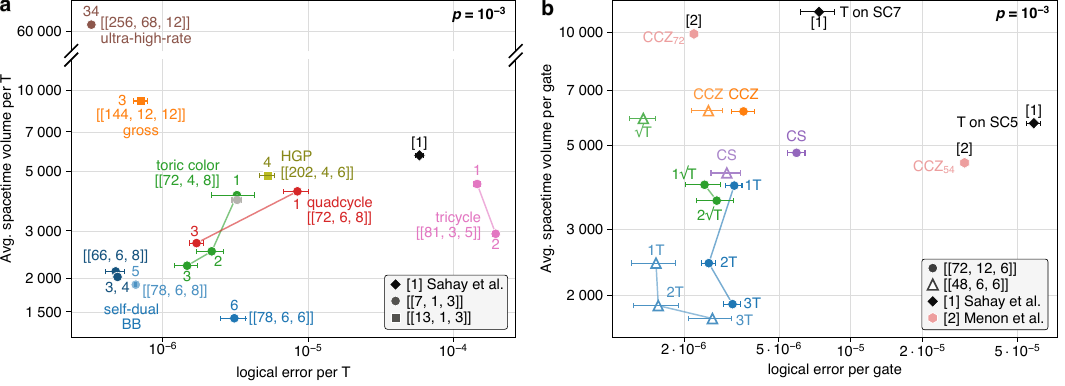}
    \caption{\justifying \textbf{Logical non-Clifford gates in high-rate qLDPC codes. }(a)
    Logical $\overline{\mathrm{T}}$ gates in different host codes. We prepare logical $\ket{\overline{\mathrm{T}}}$ states in $[[7,1,3]]$ color codes (circles) and $[[13,1,3]]$ surface codes (squares). 
    Each resource is consumed through a transversal $\overline{\mathrm{CNOT}}$, followed by a destructive measurement of the factory block in the $Z$ basis, conditional corrections, and $d_f$ rounds of stabilizer extraction on the data block.
    Numbers beside the points indicate the number of logical gates produced per accepted run. 
    The gray point shows the previous single-$\overline{\mathrm{T}}$ gate on BB72 for comparison. 
    Additional hosts comprise self-dual BB codes~\cite{bravyi2024high, liang2025selfdual} (blue), the gross code~\cite{yoder2025tour} (orange), a toric color code~\cite{bombin2006topological}
    (green), a hypergraph product code~\cite{tillich2014quantum} (olive), a tricycle code~\cite{jacob2025single,menon2026magic} (pink), a quadcycle code ~\cite{menon2026single} (red), and an ultra-high rate pair-partition code  (PP256) hosting 34 seven-qubit color codes (brown). 
    The black diamond shows the surface-code cultivation and lattice-surgery benchmark based on Ref.~\cite{sahay2026fold}. The broken vertical axis accommodates the large PP256 cost at $p=10^{-3}$.
    (b) We compare the performance of non-Clifford magic gates in BB72 (circles, darker color) and the self-dual BB48 (triangles, lighter color) at  $p=10^{-3}$. The CS and CC$Z$ gates require two and three embedded $[[7,1,3]]$ codes, respectively. 
    The $\sqrt{\overline{\mathrm{T}}}$ gate uses embedded $[[15,1,3]]$ codes. 
    The LER is the largest single-target error for parallel single-qubit gates and the joint target error for CS and CC$Z$. Benchmark [2] uses a state-of-the-art tricycle-quadcycle code factory for CC$Z$ state preparation~\cite{menon2026single}. 
    }
    \label{fig:more_gates_and_codes}
\end{figure*}

\subsection{Parallel high-fidelity $\overline{\mathrm{T}}$ gates in BB72}\label{sec:T_in_BB72}

We may prepare several logical $\ket{\overline{\mathrm{T}}}$ states within one host $[[72,12,6]]$ BB72 code block by embedding independently prepared small codes into the full host register. 
Specifically, we consider embedding up to three copies of the $[[7,1,3]]$ code~\cite{steane1996multiple, bombin2006topological} and up to four copies of the $[[13,1,3]]$ unrotated surface code~\cite{dennis2002topological}. 
Each embedded small code supplies one magic state in the host.

Figure~\ref{fig:overview}(b) shows the cost and LER at $p=10^{-3}$ after consumption. 
Preparing several states at once in one BB72 block reduces the cost per gate because the outputs share the escape and consumption circuit. 
Note that the savings per copy cannot be extrapolated, because the embedding and physical circuits for each instance are constructed independently and may contain additional individual checks. 

The three-copy $[[7,1,3]]$ construction gives the lowest cost per logical $\overline{\mathrm{T}}$ gate: approximately $1.9\times10^3$ with a LER of approximately $3.2\times10^{-6}$. 
Note that bare memory protocols on BB72 already have an estimated LER of $\varepsilon_{\mathrm{mem}} \approx 1.3 (2.8) \times 10^{-6}$ for $d_f = 3~ (d = 6)$, approximately half the LERs of our full scheme; this demonstrates that the logical gates do not materially degrade memory performance.
The three-copy $[[7,1,3]]$ construction keeps in total about $36\%$ of its attempts at $p=10^{-3}$ and $90\%$ at $p=10^{-4}$ (Fig.~\ref{fig:acceptance_rates}).

We compare our results with state-of-the-art methods for addressable non-Clifford gates in BB72.
These methods include magic-state cultivation using initial surface codes~\cite{sahay2026fold} or color codes~\cite{gidney2024magic} that are grown into distance-five and distance-seven surface codes. The simulation of both of these cultivation protocols uses full postselection until the distance-five and distance-seven surface code is reached. The $\overline{\mathrm{T}}$ gate is subsequently applied to a data-qubit register by means of code surgery into BB72, detailed in App.~\ref{app:lattice_surgery}. 
We further compare our protocols to a cultivated surface code~\cite{sahay2026fold} coupled to the BB72 code through an addressable chain-map $\overline{\mathrm{CNOT}}$~\cite{huang2023homomorphic, benhemou2026automated}, as detailed in App.~\ref{app:chainmap_cnot}. 

Note that consumption adds less than $4\%$ to the spacetime cost of our scheme because of the efficiency of transversal consumption of the host code. 
In contrast, code surgery requires auxiliary qubits and repeated merged-check measurements, which substantially increase both cost and error in the benchmark circuits. 
Surface- or color-code cultivation followed by a chain-map $\overline{\mathrm{CNOT}}$ similarly shares a smaller consumption overhead; however, the initial escape cannot be parallelized, and thus traditional cultivation experiences higher costs.
Therefore, our construction of multiple magic states in one host code and transversal consumption achieves lower cost and lower LER than existing benchmarks at practical physical error rates.

\subsection{Beyond BB72: Arbitrary host qLDPC codes}\label{sec:other_hosts}

While we have focused on BB72 thus far, embedding does not require a particular qLDPC host.
Indeed, we simply require the choice of $\mathcal{C}_{\mathrm{host}} + \{\mathcal{C}_{\mathrm{emb}} \}$ to satisfy the conditions in Sec.~\ref{sec:embedding_conditions}.
In this section, we restrict $ \{\mathcal{C}_{\mathrm{emb}} \}$ to be a $[[7, 1, 3]]$ or surface codes prepared in $\ket{\overline T}$, but consider as $\mathcal{C}_{\mathrm{host}} $ additional high-rate qLDPC codes.
These codes include translationally invariant~\cite{bravyi2024high, bombin2006topological}, hypergraph product~\cite{tillich2014quantum}, tricycle and quadcycle~\cite{jacob2025single,menon2026magic,menon2026single, hirasaki2026ccz}, and ultra-high-rate pair-partition~\cite{okada2026pair,maskara2026efficient} codes. 
The code definitions and embeddings demonstrating the viability of each $\mathcal{C}_{\mathrm{host}} + \{\mathcal{C}_{\mathrm{emb}} \}$ choice are given in App.~\ref{app:embedding_illustrations}.

Figure~\ref{fig:more_gates_and_codes}(a) shows the LER and cost of each protocol at $p=10^{-3}$.
The self-dual BB codes (blue) support the densest found embedding of self-dual $[[7, 1, 3]]$ codes. 
Intuitively, if both $\mathcal{C}_{\mathrm{host}} , \{\mathcal{C}_{\mathrm{emb}} \}$ are self-dual, it becomes easier to find a valid embedding for multiple copies. We find embeddings of up to four copies of $[[7, 1, 3]]$ codes in $[[66,6,8]]$, five in $[[78,6,8]]$, and six in $[[78,6,6]]$. 
The six-copy construction has the lowest cost per applied $\overline{\mathrm{T}}$ gate and requires on average $1400$ qubit-layers at $p=10^{-3}$ and $620$ at $p=10^{-4}$.

The $[[72,6,8]]$ quadcycle code (red) accommodates three $[[7, 1, 3]]$ codes, while the $[[81,3,5]]$ tricycle code (pink) supports two copies. The tricycle code has a large asymmetry between the logical $X$ and $Z$ distances, however, which limits the LER in our protocol. 
The hypergraph product construction of the $[[202, 4, 6]]$ (olive), as shown in Fig.~\ref{fig:emb_hgp202_sc4}, naturally accommodates $k = 4$ embedded surface codes without the need for Bell pairs in the initial lattice. However, the spacetime cost for the full protocol is high because the encoding rate is substantially lower than for the other considered host-code classes. 

The ultra-high-rate pair-partition code $[[256, 68, 12]]$ PP256 (brown) demonstrates that our construction also extends to substantially larger rates of magic. We embed 34 $[[7, 1, 3]]$ codes into this host. At $p=10^{-3}$, the acceptance probability of all 34 magic states is only $3.8\times10^{-4}$, and discarded attempts raise the cost above $6\times10^4$ qubit-layers per output. 
At $p=10^{-4}$, however, the acceptance increases to $0.455$, and the cost falls to approximately $2\times10^3$ qubit-layers per output while the LER falls below $10^{-9}$. 
Note that, in contrast to the remaining data sets, the data points for the PP256 code were achieved by only sampling the lowest weight uncorrectable fault sets for feasibility of the simulation and the reported LER correspond to an estimated lower bound. 
The example of the PP256 code shows how improved physical error rates can make a large parallel factory competitive even when postselection makes the same construction expensive at higher noise rates. 
The acceptance rates at each stage of the full protocol are summarized explicitly in App.~\ref{app:acceptance_rates}.

Our protocols support the implementation of reliable logical non-Clifford gates on a range of host codes. 
The reported LERs reach $\sim 10^{-6}$ at physical error rates of $p = 10^{-3}$, and our scheme generally achieves lower cost and error than the plotted benchmark of surface-code cultivation with code surgery. 
Additional results at a physical error rate of $p = 10^{-4}$ can be found in App.~\ref{app:parallel_Ts_appendix}.

\subsection{Beyond T: CS, CC$Z$, and $\sqrt{\mathrm{T}}$ }\label{sec:additional_states}

Successfully embedding a code $\mathcal{C}_{\mathrm {emb},i}$ in a host code $\mathcal{C}_{\mathrm {host}}$  preserves its logical information through code switching. 
Notably, this does not require preparing a particular state $\ket{\overline O_i}$ in $\mathcal{C}_{\mathrm {emb},i}$, and simply requires satisfying the conditions laid out in Sec.~\ref{sec:embedding_conditions}.
Given an embedding, we can therefore cultivate alternative states $\ket{\overline O'_i}$ while retaining the same escape circuit and transversal consumption interface.
We demonstrate this flexibility by implementing $\sqrt{\mathrm{T}}=\operatorname{diag}(1,e^{i\pi/8})$, controlled-S (CS) with S$\,=\,\operatorname{diag}(1,i)$, and controlled-controlled-$Z$ (CC$Z$) gates using different $\{\mathcal{C}_{\mathrm {emb}}\}$ in BB72 and the self-dual $[[48,6,6]]$ BB code.

To extend our approach to $\sqrt{\mathrm{T}}$ gates, we choose the three-dimensional tetrahedral color code \hbox{$\mathcal{C}_{\mathrm{emb}} = [[15, 1, 3]]$}, which has a transversal $\overline{\mathrm{T}}$ gate~\cite{bombin2007topological, kubica2015universal}.
To prepare the resource state $|\sqrt{\overline{\mathrm{T}}}\rangle = (|\overline{0}\rangle +e^{i\pi/8}|\overline{1}\rangle)/\sqrt{2}$~\cite{yenilen2026fault}, similar to $\ket{T}$ cultivation, we first encode $\ket{\sqrt{{T}}}$ with a non-FT circuit and then verify the state by measuring the logical observable $\sqrt{\mathrm{T}} X \sqrt{\mathrm{T^{\dag}}} = \cos(\pi/8) X +\sin(\pi/8)Y$~\cite{yenilen2026fault}. 
We further prepare entangled resource states for CS and CC$Z$ gates using two and three embedded $[[7,1,3]]$ codes, respectively. Each small code carries one logical qubit of the resource state, and the embedding preserves their joint state during transfer to the host. 

All host states are consumed through a transversal $\overline{\mathrm{CNOT}}$, followed by host measurements and the required conditional corrections, as summarized in App.~\ref{app:transversal_consumption} for each protocol. Figure~\ref{fig:more_gates_and_codes}(b) shows the spacetime cost and LER for all listed logical gates on BB72 at a physical error rate of $p=10^{-3}$.
We compare BB72 with the $[[48,6,6]]$ host, denoted BB48 and defined in App.~\ref{app:embedding_illustrations}. 
All points include resource-state preparation, consumption, and $d_f$ subsequent noisy stabilizer extraction rounds on the receiving data block. We use the same noise model, decoder, and cost conventions as in the preceding subsection.

We compare our schemes with state-of-the-art protocols for implementing non-Clifford operations on high-rate qLDPC codes. 
Ref.~\cite{menon2026single} prepares CC$Z$ resources using 
constant-depth gates in small tricycle codes~\cite{jacob2025single, menon2026magic} and then transfers the verified states into larger quadcycle~\cite{menon2026single} or bicycle~\cite{hirasaki2026ccz} codes, reporting the lowest spacetime cost to date.

We evaluate the tricycle factory~\cite{menon2026single} using our noise model, cost conventions, and logical-error estimator. The benchmark in Fig.~\ref{fig:more_gates_and_codes}(b) includes only state preparation in quadcycle codes $[[54, 6, 6]]$ and $[[72, 6, 8]]$, whereas our points also include consumption on a data register. 
Our construction nevertheless achieves a LER of approximately $2.5\times10^{-6}$ at $6.2\times10^3$ qubit-layers per gate. The tricycle factory~\cite{menon2026single} reaches a LER of $2.2\times10^{-6}$ at $9.9\times10^3$ qubit-layers, or $3\times10^{-5}$ at $4.5\times10^3$ qubit-layers; our construction almost halves the cost or reduces the LER by up to a factor of 12, while including consumption.
These results demonstrate that our method supports a range of resource states in BB codes with LER and cost lower than comparable state-of-the-art protocols.

\subsection{Beyond fault distance 3}\label{sec:scaling_up}
\begin{figure}[!tb]
    \centering
    \includegraphics[width=\linewidth]{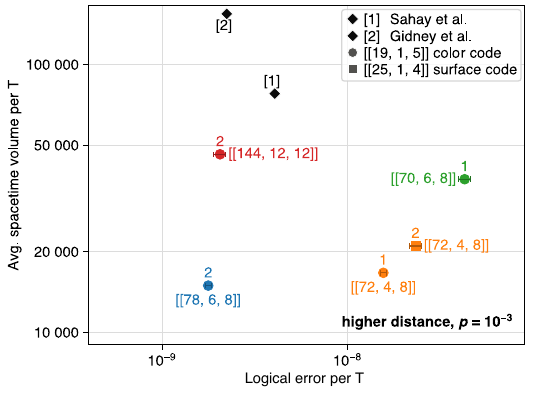}
    \caption{\justifying \textbf{Logical $\overline{\mathrm{T}}$ gates at higher distance.} We cultivate $\ket{\overline{\mathrm{T}}}$ states in the distance-five color code $[[19,1,5]]$ (circles) and the distance-four surface code $[[25,1,4]]$ (squares) at $p=10^{-3}$~\cite{gidney2024magic, sahay2026fold, claes2025cultivating} and embed each set of codes (number of states above each marker) into a variety of hosts~\cite{bravyi2024high, wang2024coprime, bombin2006topological}.
    All points include consumption on a data register and $d_f$ rounds of stabilizer extraction. 
    The black diamonds denote distance-five surface-code cultivation~[1] and color-code cultivation~[2], subsequent growth to a distance-13 surface code, and consumption through code surgery.
    }
    \label{fig:higher_distance}
\end{figure}

Until now, we have considered all embedded codes $\mathcal{C}_{\mathrm{emb}, i}$ with $d_i = 3$. We now increase the distance of $\{\mathcal{C}_{\mathrm{emb}}\}$; this allows cultivation on $\{\mathcal{C}_{\mathrm{emb}}\}$  to reach LERs of $\sim 10^{-9}$.
Specifically, we consider preparing $\ket{\overline T}$ in the distance-five color code $[[19,1,5]]$ and the distance-four unrotated surface code $[[25,1,4]]$.
Note that finding a valid embedding satisfying the conditions in Sec.~\ref{sec:embedding_conditions} becomes harder for these increased code sizes.
The higher-distance magic states are cultivated using known circuits~\cite{gidney2024magic, sahay2026fold, claes2025cultivating}.
Cultivation is followed by escape into a host qLDPC code by measuring host stabilizers twice, transversal consumption, and finally $d_f$ rounds of stabilizer extraction on the target data register.

Figure~\ref{fig:higher_distance} shows the cost and LER at $p=10^{-3}$ for the higher-distance embeddings. 
We embed two copies of the $[[19,1,5]]$ color code in the self-dual BB host $[[78,6,8]]$~\cite{bravyi2024high}, one copy in the coprime BB code $[[70,6,8]]$~\cite{wang2024coprime}, and two copies in the gross code~\cite{bravyi2024high}. The toric color code $[[72,4,8]]$~\cite{bombin2006topological} accommodates either one $[[19,1,5]]$ color code or two $[[25,1,4]]$ surface codes. These examples extend our approach to larger embedded codes in several host families.

The two-copy construction in $[[78,6,8]]$ gives the lowest cost among the examples considered, requiring $1.5\times 10^{4}$ qubit-layers per applied $\overline{\mathrm{T}}$ gate with an estimated LER of $1.8\times10^{-9}$.
We compare our constructions with surface- and color-code cultivation. 
Both of these protocols grow the distance of the code patch holding the resource state to 13 to reach low logical error rates~\cite{mehta2026practical}.
Code surgery then couples the resource patch to the $[[144,12,12]]$ data register through a joint logical measurement~\cite{williamson2026low}. 
The protocols we benchmark discard attempts that fail the postselected checks during the growth process, and we include these restarts in the cost. 
The $[[78,6,8]]$ construction reduces cost by factors of 5 and 10 relative to Refs.~\cite{sahay2026fold} and~\cite{gidney2024magic}, respectively, at a lower logical error rate. 
We restrict this comparison to code surgery because a chain-map CNOT circuit with the required fault distance was not found for these codes. 

Overall, the improvement in the LER into the gigaquop regime comes with a larger preparation cost. 
Compared with the distance-three constructions in Fig.~\ref{fig:more_gates_and_codes}(a), the distance-five embeddings lower the LER by about three orders of magnitude, at approximately 10 times the cost per $\overline{\mathrm{T}}$ gate.
Our constructions retain a substantial cost advantage of more than an order of magnitude over the benchmarks at comparable or lower logical error rates. 

\section{Discussion and outlook}\label{sec:disccussion}

This work develops a novel protocol to prepare high-fidelity magic states directly within high-rate codes. We perform cultivation in small codes, followed by parallel embedding directly into host qLDPC codes.
The resulting high-fidelity magic states can be directly consumed in high-rate codes via transversal entangling operations.
Through numerical investigation of the end-to-end gate teleportation protocol, we establish substantial reductions in spacetime overhead for non-Clifford gates compared to prior state-of-the-art approaches.

Several straightforward extensions of our method can be considered.
While we have focused on the implementation of addressable non-Clifford gates in the main text, we note that efficient Clifford gates may also be implemented by a similar procedure of cultivation, embedding, and transversal teleportation \cite{xu2025batched}. We detail this in App.~\ref{app:clifford_factories}.
Thus, we provide an alternative to possibly high-overhead  surgery and restricted low-depth unitaries~\cite{sahay2026chainmap,benhemou2026automated,sahay2026fault,dua2026csscodesuniversal, nelson2026syndromes, akahoshi2024partially} for addressable Clifford computation.

\begin{figure}[!tb]
    \centering
    \includegraphics[width=\linewidth]{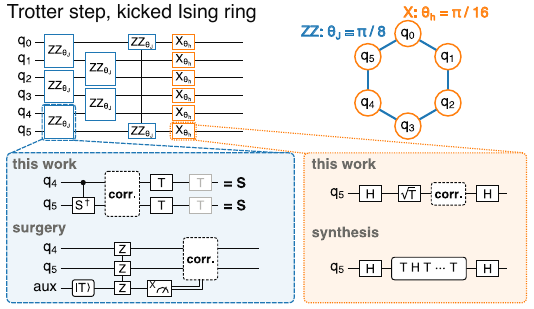}
    \caption{\justifying \textbf{Parallel embedding for one evolution of a six-spin kicked Ising ring.} 
    In our implementation, the pairwise $ZZ$ interactions are recompiled into CS$^\dagger$ and two T gates that amount to an S gate per qubit. 
    Ref.~\cite{litinski2019game} instead implements the same rotation by consuming a $\ket{\overline{\mathrm{T}}}$ state on an auxiliary logical qubit along with surgery. 
    The transverse global $X$ rotation can be implemented directly using the available $\sqrt{\overline{\mathrm{T}}}$ gates in our framework, while prior work uses $\ket{\overline{\mathrm{T}}}$-state injection through surgery~\cite{williamson2026low, yoder2025tour} and Clifford+T synthesis~\cite{ross2016optimal}. }
    \label{fig:ising_figure}
\end{figure}

Further, we investigate the improvements that our protocol may offer in the context of larger quantum algorithms conducted with high-rate qLDPC codes.
To this end, we perform preliminary analysis for small logical primitives, indicating significant improvements over prior approaches. 
We analyze two logical circuits that fit within a single BB48 register, namely a two-bit adder~\cite{cuccaro2004new, gu2026discovering, gidney2018halving} and one evolution step of a six-spin Ising ring~\cite{kim2023evidence}, as summarized in App.~\ref{app:adder_and_ising}. 
These circuits represent two common workloads: sequential arithmetic and quantum simulation with layers of commuting interactions. 
For the adder, we reduce both the spacetime cost and the LER by a factor of $4$ at $p=10^{-3}$. 
Savings for the six-spin Ising ring, illustrated in Fig.~\ref{fig:ising_figure}, are even more pronounced due to direct access to small-angle rotations~\cite{ismail_transversal_2025, ismail_fast_2026, akahoshi2025compilation}: our approach can decrease LER by two orders of magnitude and total spacetime cost by $60\times$. 

One outstanding question relates to the practicality of our scheme in realistic hardware settings. In particular, systems with reconfigurable architectures such as shuttling-based trapped-ion~\cite{hilder2022fault, valentini2025demonstration, ransford2025helios} or neutral-atom platforms~\cite{bluvstein2025architectural, tao2024high, gyger2024continuous, lib2026velocity, li2026fast} appear most suitable for realizing these methods.
While in the main text, we consider an architecture-agnostic noise model, in App.~\ref{app:realistic_error_models} we present simulations of our protocols under noise models inspired by trapped-ion and neutral-atom platforms. 
These results suggest that our proposed advantages over prior benchmarks will likely carry forward into more realistic regimes. At the same time, practical implementation of our protocol will require careful scheduling and tailoring of all operations to the capabilities of hardware platforms and noise models. More specifically, executing the embedding circuit on reconfigurable platforms may require relatively complex movement sequences and potentially multiple circuit layers. 
While this work focuses on the broad embedding framework, which includes switching between seemingly unrelated codes, these overheads motivate co-designing the embedded and host codes for hardware-efficient embedding and syndrome extraction circuits~\cite{menon2026magic, menon2026single, zhou2026parallelalgebraicsurgery}.
Detailed studies, benchmarking, and optimization of our protocols to specific hardware platforms are  interesting co-design tasks that are left for future work. 

In particular, we note that  the presented constructions have substantial room for further optimization. In this work,  
we designed circuits for a prescribed fault distance. Instead, 
optimizing directly for cost and LER at a given physical error rate may favor fewer verification steps for a  possibly smaller fault distance.
Sliding-scale postselection provides another systematic way to explore this balance. 
So far, we have postselected on \emph{any} detected error before the consumption of the host code. 
A decoder may instead estimate the reliability of the available measurement records and use a tunable threshold to determine whether a run is discarded or a correction is applied~\cite{gidney2024magic, mehta2026practical}. 
Combining this approach with practical decoders such as belief-propagation (BP) and ordered-statistics decoding~\cite{panteleev2021degenerate} or Relay-BP~\cite{mueller2025relay} could broaden the operating regime of embedding. 

More broadly, while we have proposed efficient logic via parallel embedding and systematically tested its performance, we have not rigorously established the limits of this approach.
It may be possible to embed more codes that further vary in distance, family, and number of copies into a range of larger host codes with a more structured and exhaustive search. 
Finding optimal solutions in this space could further reduce the overhead of high-fidelity magic. 

Our results establish a new approach for parallel fault-tolerant logic through code switching of cultivated states directly into high-rate codes.
Our analysis shows that this strategy has a potential to substantially reduce cost and LER compared to state-of-the-art approaches.
These reductions offer a promising new route towards practically relevant quantum computation with realistic physical-qubit and error budgets.

\textit{Note added.}
During the preparation of this manuscript, the authors of Ref.~\cite{yu2026efficient} demonstrated T-state preparation by means of cultivation and code switching in bicycle chain codes, a subclass of self-dual qLDPC codes. In contrast, our approach makes use of embedding, is applicable to arbitrary host codes, and extends to a range of non-Clifford gates. 
We were also made aware of concurrent work by G. Lee on \emph{In situ cultivation in high-rate processor codes via quotients}, which proves that a magic state cultivated in a quotient of a high-rate processor code can be grown in place into the processor code without lowering the fault distance. 
Additional related work in preparation outlines complementary methods for efficient magic gates in high-rate qLDPC codes~\cite{baranes2026magic}.

\section*{Acknowledgments}
We are grateful to Michael Gullans, Arpit Dua and Milan Kornjača for insightful discussions. 
We thank Eric Zhu for testing our package \emph{EmbeddingFinder}. 
This work was funded by the National Science Foundation QLCI-FTQS (grant number OSI-2553619) and the Center for Ultracold Atoms, an NSF Frontiers Center NSF NQVL (grant number 2533041). 
We further acknowledge support by IARPA and the Army Research Office, under the Entangled Logical Qubits program (grant number W911NF 23-2-0219), by DARPA MeasQuIt (grant number HR0011-26-3-E122) and QuEra Computing (grant number A62420). This work is funded in part by the Gordon and Betty Moore Foundation through Grant GBMF13896 to the MIT Quantum Initiative (QMIT) to support the work of K.S.
G.B. further acknowledges support from the Jane Street Graduate Research Fellowship.

\textit{AI Disclosure.} We used Claude Opus 5.5 for assistance with creating figures and code writing. All circuits were verified by the authors and by another independent Claude agent. 
We used ChatGPT-6 Astra to review text content, grammar and style. The authors wrote, revised, and finalized the full manuscript.

\section*{Author contributions}
F. B. developed the presented protocols. 
K. S., G. B., and R.M. contributed to the design and verification of the presented protocols. 
All authors contributed to writing the manuscript.

\textit{Data availability}
The data provided in the figures in this article, the explicit circuits and simulation code are available at \url{https://doi.org/10.5281/zenodo.25026552}.
We further provide a Python package for finding embeddings in a given host code. The package is available at \url{https://github.com/FriederikeButt/EmbeddingFinder}. 

\section*{Competing interests}
M. D. L. is a co-founder, shareholder and Chief Scientist of QuEra Computing. R.M. is a consultant for QuEra Computing. The remaining authors declare no competing interests.

\newpage
\bibliography{References}
\clearpage

\appendix
\section{Relevant qLDPC codes}\label{app:qldpc_background}

qLDPC codes are stabilizer codes with sparse error checks: each check acts on a bounded number of physical qubits, and each physical qubit participates in a bounded number of checks, independent of code size~\cite{mackay2004sparse, breuckmann2021quantum, tillich2014quantum}. 
Translationally invariant qLDPC codes use the same stabilizer patterns across a periodic grid~\cite{bravyi2024high}. These codes, which include the family of bivariate bicycle (BB) codes~\cite{bravyi2024high}, can be described by polynomials whose terms specify the positions of the participating qubits relative to each check.  
We now briefly describe the structure of BB codes in order to provide context for our construction. 

The data qubits of BB codes are divided into two sets, $L$ and $R$, as shown in Fig.~\ref{fig:embedding_explanation}. On an $\ell\times m$ periodic grid, each set contains $\ell m$ qubits indexed by coordinates $(i,j)$. 
Each qubit is specified by its set and its coordinates. 
Two polynomials, $a(x,y)$ and $b(x,y)$, specify the support of an $X$ check on the $L$ and $R$ grids, respectively. The variables $x$ and $y$ represent displacements along the two grid directions, so a monomial term $x^uy^v$ selects the site displaced by $(u,v)$ from the check position. 
For example, the polynomial $1+x+y$ selects the reference site $(0,0)$ and its neighbors at offsets $(1,0)$ and $(0,1)$. Translating the $(a,b)$ patterns together across the grid generates all $X$ checks. 
We similarly obtain $Z$ check $(i,j)$ by using the terms of $b$ to select qubits in $L$ and those of $a$ to select qubits in $R$, taking each displacement in the opposite direction as compared to the $X$ checks. 

Beyond BB codes, related tricycle and quadcycle constructions use three and six defining polynomials and qubit sets, respectively~\cite{jacob2025single, menon2026single}. These constructions fit within the more general framework of multicycle codes \cite{lin2026abelian, mian2026multivariate}. Keeping the number of polynomial terms bounded for a fixed number of qubit sets and check types ensures that the resulting checks remain sparse as the code grows.
We now define the embedded and host codes. 
In these appendices, we also refer to the host qubit register as the \textit{factory} register.

\subsection{Embedded codes}
We describe three distance-three codes here, each encoding one logical qubit.

\begin{figure*}[!tb]
    \centering
    \includegraphics[width=\linewidth]{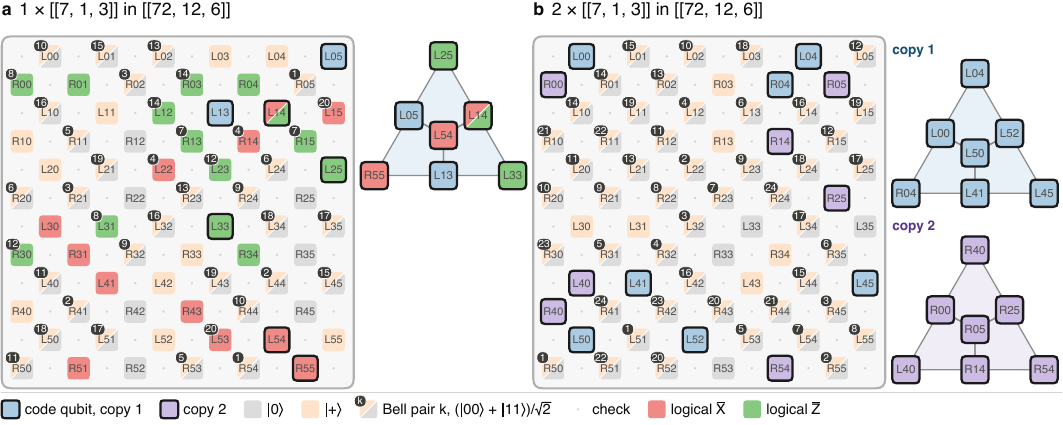}
    \caption{\justifying \textbf{One and two $[[7,1,3]]$ copies in $[[72,12,6]]$.} Each triangle shows one color-code copy and its assignment to host qubits. (a) One copy, used to prepare resources for T in Fig.~\ref{fig:overview}(b). The embedding uses 7 small-code qubits, 15 qubits in $|+\rangle$, 10 in $|0\rangle$, and 20 Bell pairs. All 11 spectators are in $|\overline{+}\rangle$. (b) Two copies, used for T$^{\otimes2}$ in Figs.~\ref{fig:overview} and \ref{fig:more_gates_and_codes} and CS in Fig.~\ref{fig:more_gates_and_codes}(a). The embedding uses 14 small-code qubits, 6 qubits in $|+\rangle$, 4 in $|0\rangle$, and 24 Bell pairs. Six spectators are in $|\overline{+}\rangle$ and four are in $|\overline{0}\rangle$.}
    \label{fig:emb_bb72_steane12}
\end{figure*}

\begin{figure*}[!tb]
    \centering
    \includegraphics[width=\linewidth]{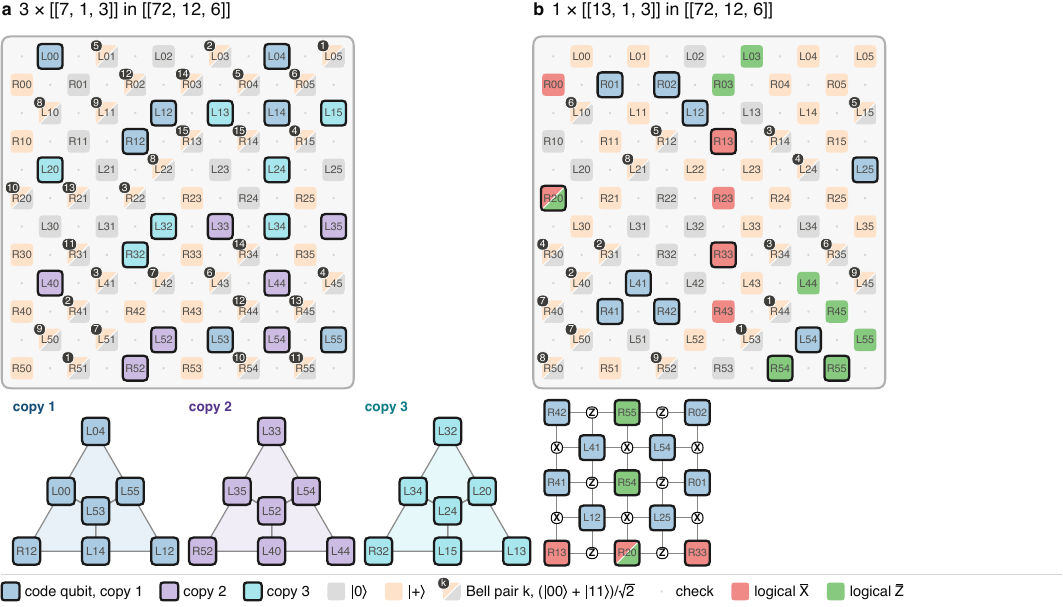}
    \caption{\justifying \textbf{Color- and surface-code embeddings in $[[72,12,6]]$.} (a) Three $[[7,1,3]]$ copies, used for T$^{\otimes3}$ in Figs.~\ref{fig:overview} and \ref{fig:more_gates_and_codes}, and CC$Z$ in Fig.~\ref{fig:more_gates_and_codes}(a). The embedding uses 21 small-code qubits, 12 qubits in $|+\rangle$, 9 in $|0\rangle$, and 15 Bell pairs. Six spectators are in $|\overline{+}\rangle$ and three are in $|\overline{0}\rangle$. (b) One $[[13,1,3]]$ surface-code copy, used for T in Fig.~\ref{fig:overview}(b). The embedding uses 13 small-code qubits, 24 qubits in $|+\rangle$, 17 in $|0\rangle$, and 9 Bell pairs. All 11 spectators are in $|\overline{+}\rangle$. The surface-code diagram marks the check positions; $\overline{X}$ acts on the top row and $\overline{Z}$ on the left column.}
    \label{fig:emb_bb72_mixed}
\end{figure*}

The $[[7,1,3]]$ code is the smallest error-correcting triangular color code~\cite{steane1996multiple, bombin2006topological} and is shown in Figs.~\ref{fig:emb_bb72_steane12}, \ref{fig:emb_bb72_mixed}, \ref{fig:emb_bb48_steane12} and~\ref{fig:emb_bb48_steane23}. 
Three four-qubit faces support an $X$ and a $Z$ stabilizer each. We can choose the logical representatives $\overline{X}=X^{\otimes7}$ and $\overline{Z}=Z^{\otimes7}$.

\begin{figure*}[!tb]
    \centering
    \includegraphics[width=0.9\linewidth]{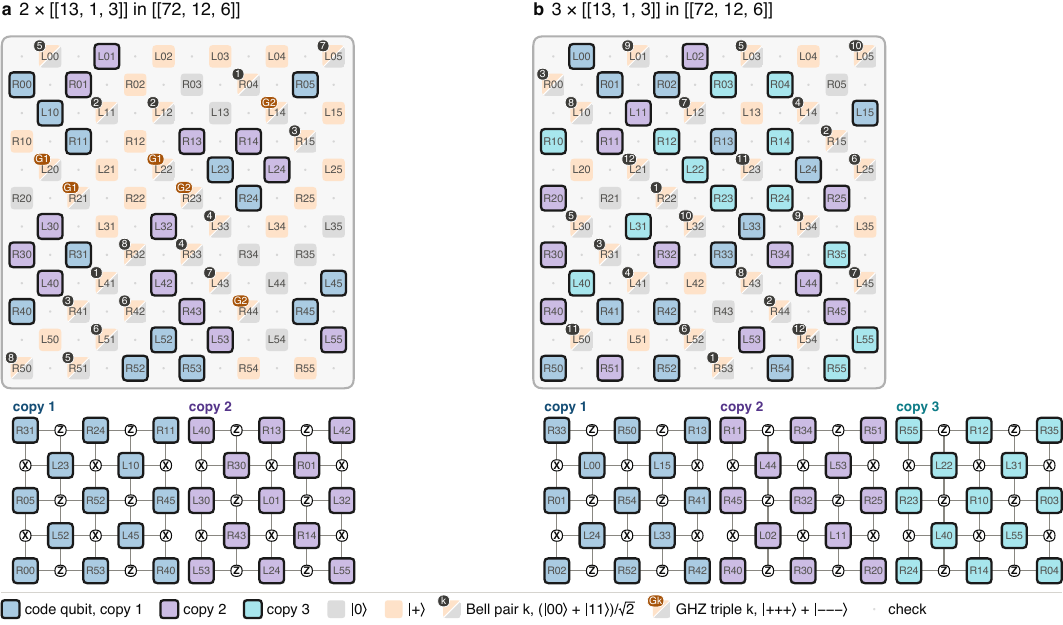}
    \caption{\justifying \textbf{Two and three $[[13,1,3]]$ surface-code copies in $[[72,12,6]]$.} These embeddings prepare the T resources reported in Fig.~\ref{fig:overview}(b). (a) Two copies use 26 small-code qubits, 16 qubits in $|+\rangle$, 8 in $|0\rangle$, 8 Bell pairs, and 2 triples in $|\mathrm{GHZ}_X\rangle$. All 10 spectators are in $|\overline{+}\rangle$. (b) Three copies use 39 small-code qubits, 6 qubits in $|+\rangle$, 3 in $|0\rangle$, and 12 Bell pairs. Four spectators are in $|\overline{+}\rangle$ and five are in $|\overline{0}\rangle$. Each small-code diagram marks the check positions and the assignment to host qubits.}
    \label{fig:emb_bb72_sc23}
\end{figure*}

\begin{figure*}[!tb]
    \centering
    \includegraphics[width=0.9\linewidth]{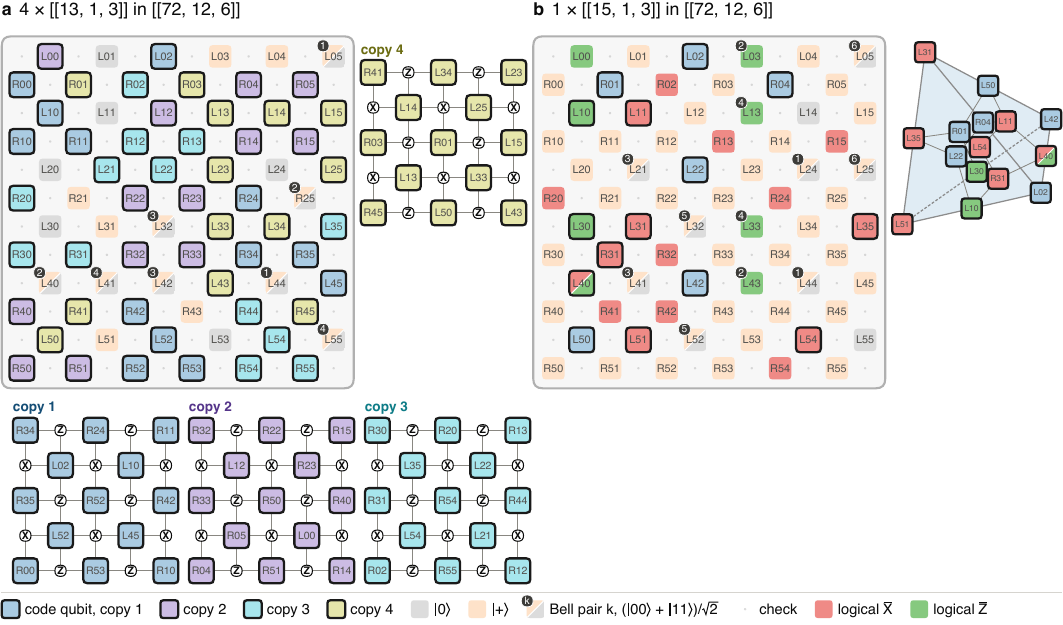}
    \caption{\justifying \textbf{Surface-code and Reed--Muller embeddings in $[[72,12,6]]$.} (a) Four $[[13,1,3]]$ copies, used for T in Fig.~\ref{fig:overview}(b). The embedding uses 52 small-code qubits, 6 qubits in $|+\rangle$, 6 in $|0\rangle$, and 4 Bell pairs. Four spectators are in $|\overline{+}\rangle$ and four are in $|\overline{0}\rangle$. (b) One $[[15,1,3]]$ copy, used for T in Fig.~\ref{fig:overview}(b) and $\sqrt{\mathrm{T}}$ in Fig.~\ref{fig:more_gates_and_codes}(b). The embedding uses 15 small-code qubits, 42 qubits in $|+\rangle$, 3 in $|0\rangle$, and 6 Bell pairs. All 11 spectators are in $|\overline{+}\rangle$. The Reed--Muller diagram identifies each small-code qubit by the sum of its row and column headers.}
    \label{fig:emb_bb72_sc4_qrm1}
\end{figure*}

The $[[13, 1, 3]]$ code is the unrotated planar surface code~\cite{dennis2002topological} of distance three, as shown in Figs.~\ref{fig:emb_bb72_mixed},~\ref{fig:emb_bb72_sc23}, and ~\ref{fig:emb_bb72_sc4_qrm1}. 
We place data qubits and checks on a $5\times5$ grid with coordinates $(r,c)$, $r,c\in\{0,\ldots,4\}$, where $r$ labels rows from the top. 
The 13 data qubits sit at the sites with $r+c$ even, the six $X$ checks at the sites with $r$ odd and $c$ even, and the six $Z$ checks at the sites with $r$ even and $c$ odd. Each check acts on its nearest data qubits, so checks on the boundary have weight three and checks in the interior weight four. 
One representation of $\overline{X}$ has support on the three data qubits of the top row and a representation of $\overline{Z}$ on the three data qubits of the left column.

\begin{figure*}[!tb]
    \centering
    \includegraphics[width=0.96\linewidth]{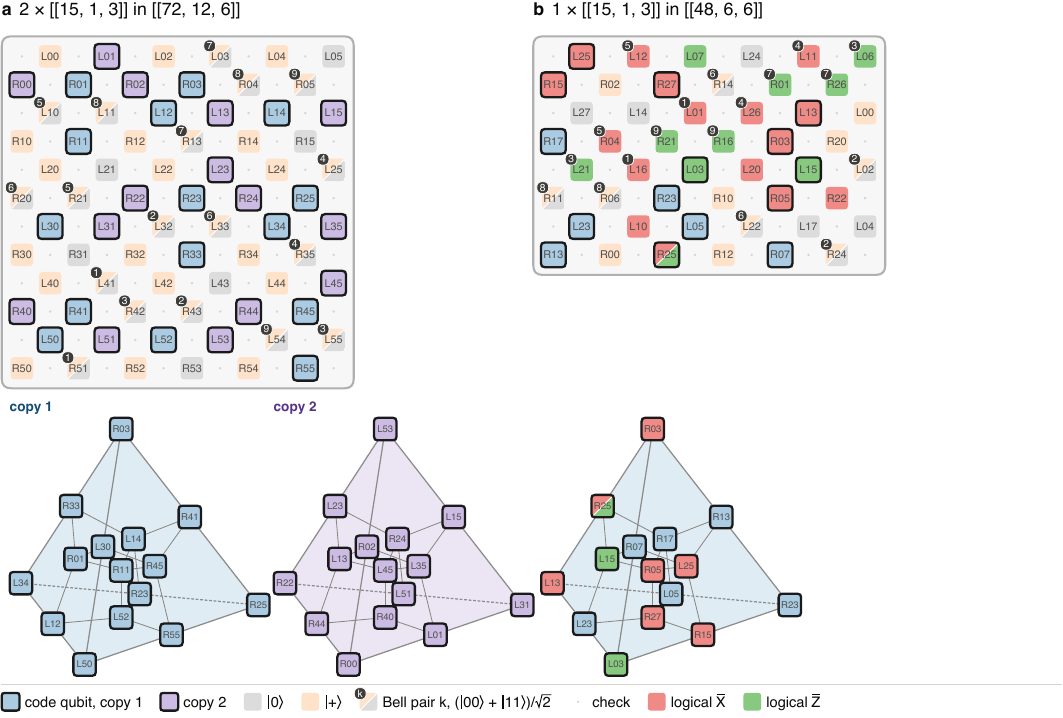}
    \caption{\justifying \textbf{$[[15,1,3]]$ Reed--Muller embeddings in the two hosts.} (a) Two copies in $[[72,12,6]]$, used for T$^{\otimes2}$ in Fig.~\ref{fig:overview}(b) and $(\sqrt{\mathrm{T}})^{\otimes2}$ in Fig.~\ref{fig:more_gates_and_codes}(a). The embedding uses 30 small-code qubits, 18 qubits in $|+\rangle$, 6 in $|0\rangle$, and 9 Bell pairs. Five spectators are in $|\overline{+}\rangle$ and five are in $|\overline{0}\rangle$. (b) One copy in $[[48,6,6]]$, used for $\sqrt{T\mathrm{T}}$ in Fig.~\ref{fig:more_gates_and_codes}(b). The embedding uses 15 small-code qubits, 9 qubits in $|+\rangle$, 6 in $|0\rangle$, and 9 Bell pairs. Three spectators are in $|\overline{+}\rangle$ and two are in $|\overline{0}\rangle$. The small-code labels follow Fig.~\ref{fig:emb_bb72_sc4_qrm1}. The $[[48,6,6]]$ layout places each check next to four of its eight participating qubits. Its top and bottom boundaries are identified without a shift, while its left and right boundaries are identified with a shift of six rows.}
    \label{fig:emb_qrm2_bb48qrm}
\end{figure*}

\begin{figure*}[!tb]
    \centering
    \includegraphics[width=0.96\linewidth]{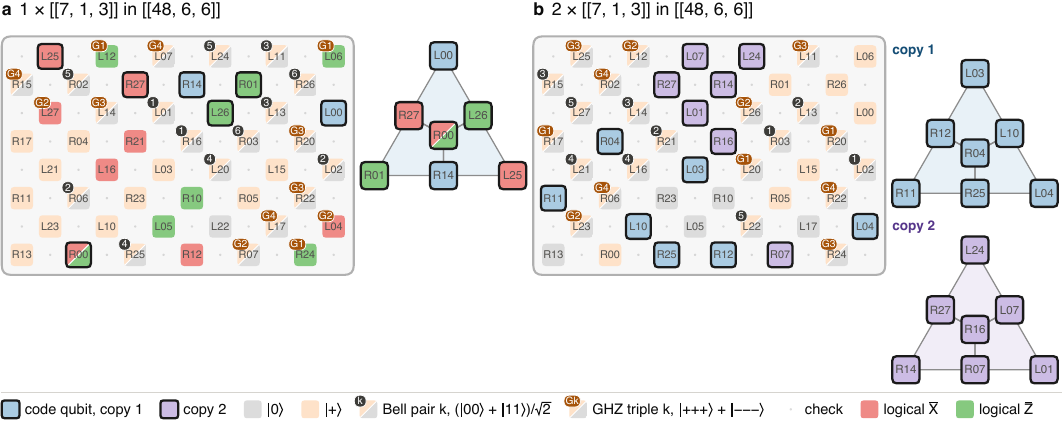}
    \caption{\justifying \textbf{One and two $[[7,1,3]]$ copies in $[[48,6,6]]$.} These embeddings prepare resources for T, and for T$^{\otimes2}$, respectively, in Fig.~\ref{fig:more_gates_and_codes}(a). (a) One copy uses 7 small-code qubits, 14 qubits in $|+\rangle$, 3 in $|0\rangle$, 6 Bell pairs, and 4 triples in $|\mathrm{GHZ}_X\rangle$. All five spectators are in $|\overline{+}\rangle$. (b) Two copies use 14 small-code qubits, 7 qubits in $|+\rangle$, 5 in $|0\rangle$, 5 Bell pairs, and 4 triples in $|\mathrm{GHZ}_X\rangle$. All four spectators are in $|\overline{+}\rangle$. The host layout follows Fig.~\ref{fig:emb_qrm2_bb48qrm}.}
    \label{fig:emb_bb48_steane12}
\end{figure*}

\begin{figure*}[!tb]
    \centering
    \includegraphics[width=0.95\linewidth]{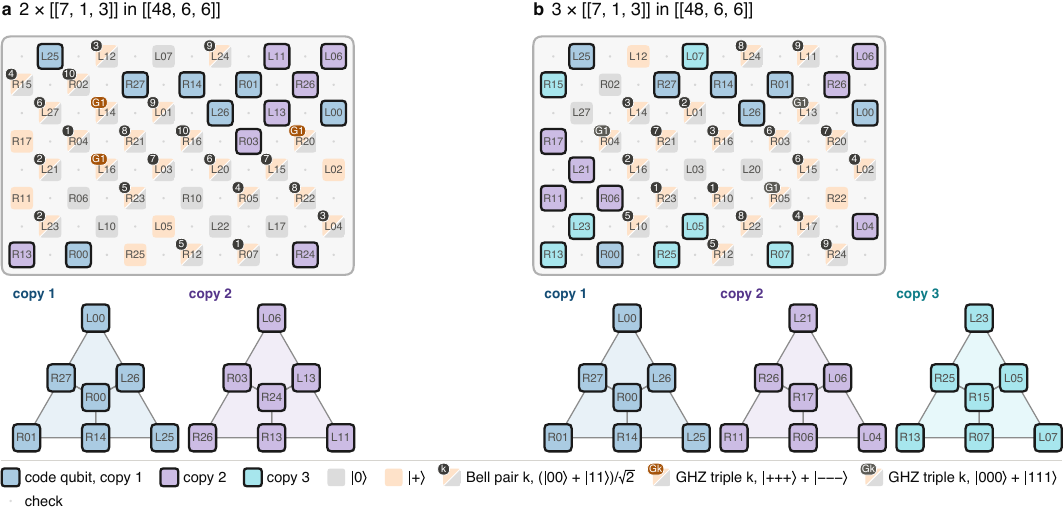}
    \caption{\justifying \textbf{Two and three $[[7,1,3]]$ copies in $[[48,6,6]]$.} (a) Two copies, used for $CS$ in Fig.~\ref{fig:more_gates_and_codes}. The embedding uses 14 small-code qubits, 5 qubits in $|+\rangle$, 6 in $|0\rangle$, 10 Bell pairs, and one triple in $|\mathrm{GHZ}_X\rangle$. All four spectators are in $|\overline{+}\rangle$. (b) Three copies, used for T$^{\otimes3}$ in and CC$Z$ in Fig.~\ref{fig:more_gates_and_codes}(b). The embedding uses 21 small-code qubits, 2 qubits in $|+\rangle$, 4 in $|0\rangle$, 9 Bell pairs, and one triple in $|\mathrm{GHZ}_Z\rangle$. Two spectators are in $|\overline{+}\rangle$ and one is in $|\overline{0}\rangle$. The host layout follows Fig.~\ref{fig:emb_qrm2_bb48qrm}.}
    \label{fig:emb_bb48_steane23}
\end{figure*}

The $[[15,1,3]]$ quantum Reed--Muller code~\cite{bombin2007topological, anderson2014fault, butt2024fault} is defined on a tetrahedron divided into four cells, as shown in Fig.~\ref{fig:emb_bb72_sc4_qrm1} and Fig.~\ref{fig:emb_qrm2_bb48qrm}. Each cell supports a weight-eight $X$ stabilizer. The $Z$ stabilizers are generated by ten independent weight-four operators supported by the faces of the cells. The logical Pauli operators act on all 15 qubits as $\overline{X}=X^{\otimes15}$ and $\overline{Z}=Z^{\otimes15}$. 
The code supports a transversal logical $\overline{\mathrm{T}}$ gate: applying T$^\dagger$ to every physical qubit implements $\overline{\mathrm{T}}$ in this logical convention~\cite{anderson2014fault}.

\subsection{Host codes}\label{app:host_code_definitions}

\begin{table*}
    \caption{\textbf{Host codes used in this work.} Codes with $b(x,y)=a(x^{-1},y^{-1})$ are self-dual.}
    \begin{tabular}{llcllc}
    \hline
        Code name & Parameters & $\ell\times m$ & $a(x,y)$ & $b(x,y)$ & Appears in (Fig.) \\
        \hline
        BB72 & $[[72,12,6]]$~\cite{bravyi2024high} & $6\times6$ & $1+x+x^{-1}y^{3}$ & $1+y+x^{3}y^{-1}$ &
            \ref{fig:overview}(b),
            \ref{fig:embedding_explanation},
            \ref{fig:more_gates_and_codes}(a), \ref{fig:Cliffords_in_BB} \\
        BB48 & $[[48,6,6]]$~\cite{liang2025selfdual} & $3\times8$ & $1+y+xy^{3}+xy^{5}$ & $a(x^{-1},y^{-1})$ &
            \ref{fig:more_gates_and_codes}(b), \ref{fig:Cliffords_in_BB}, \ref{fig:algorithm_compilation} \\
        Gross & $[[144,12,12]]$~\cite{bravyi2024high} & $12\times6$ & $x^{3}+y+y^{2}$ & $y^{3}+x+x^{2}$ &
            \ref{fig:more_gates_and_codes}(a), \ref{fig:higher_distance} \\
        Coprime BB & $[[70,6,8]]$~\cite{wang2024coprime} & $5\times7$ & $1+xy+y^{5}$ & $1+xy+x^{2}y^{5}$ &
            \ref{fig:higher_distance} \\
        toric 6.6.6 color code & $[[72,4,8]]$~\cite{bombin2006topological} & $6\times6$ & $1+x+y$ & $a(x^{-1},y^{-1})$ &
            \ref{fig:higher_distance} \\
              & $[[66,6,8]]$ & $3\times11$ & $1+y+xy^{2}+xy^{6}$ & $a(x^{-1},y^{-1})$ &
            \ref{fig:more_gates_and_codes}(a), \ref{fig:higher_distance} \\
              & $[[78,6,6]]$ & $3\times13$ & $1+x+y+xy^{3}$ & $a(x^{-1},y^{-1})$ &
            \ref{fig:more_gates_and_codes}(a), \ref{fig:higher_distance} \\
              & $[[78,6,8]]$ & $3\times13$ & $1+y+xy^{3}+xy^{7}$ & $a(x^{-1},y^{-1})$ &
            \ref{fig:more_gates_and_codes}(a), \ref{fig:higher_distance} \\
             \hline
    \end{tabular}
    \label{tab:host_codes}
\end{table*}

The bivariate bicycle codes we consider are listed in Tab.~\ref{tab:host_codes}. Tricycle and quadcycle codes extend the polynomial construction to three and four defining polynomials, respectively~\cite{menon2026single}. 
The $[[81,3,(15,5)]]$ tricycle code uses three qubit sets on a $3\times9$ grid, giving $n=3\ell m=81$. Its defining polynomials are
\begin{equation}
    a=1+y,\qquad b=x+y^2,\qquad c=x^2+y^2,
\end{equation}
and its check matrices are
\begin{equation}
    H_X=\begin{pmatrix} A^{\mathsf T} & B^{\mathsf T} & C^{\mathsf T}\end{pmatrix},
    \qquad
    H_Z=\begin{pmatrix}
        C & 0 & A\\
        0 & C & B\\
        B & A & 0
    \end{pmatrix},
\end{equation}
obtained by expanding the polynomials in their binary matrix representations. 

The considered tricycle code instance has asymmetric distances $d_X=15$ and $d_Z=5$, where $d_X$ and $d_Z$ are the minimum weights of nontrivial logical $X$-type and $Z$-type operators.

The $[[72,6,8]]$ quadcycle code~\cite{menon2026single} has six sectors of qubits, each a copy of the $3\times4$ torus $\mathbb{Z}_3\times\mathbb{Z}_4$ ($\ell=3$, $m=4$), giving $n=6\ell m=72$.
Its four polynomials are
\begin{align}
    a&=1+xy,\qquad b=1+y,\qquad \nonumber\\
    c&=x+y,\qquad d=1+x+x^2+y^2.
\end{align}
The polynomials define the check matrices
\begin{equation}
    H_X=\begin{pmatrix}
        C^{\mathsf T} & 0 & B^{\mathsf T} & D^{\mathsf T} & 0 & 0\\
        0 & C^{\mathsf T} & A^{\mathsf T} & 0 & D^{\mathsf T} & 0\\
        A^{\mathsf T} & B^{\mathsf T} & 0 & 0 & 0 & D^{\mathsf T}\\
        0 & 0 & 0 & A^{\mathsf T} & B^{\mathsf T} & C^{\mathsf T}
    \end{pmatrix},
\end{equation}
\begin{equation}
    H_Z=\begin{pmatrix}
        B & A & C & 0 & 0 & 0\\
        D & 0 & 0 & C & 0 & A\\
        0 & D & 0 & 0 & C & B\\
        0 & 0 & D & B & A & 0
    \end{pmatrix}.
\end{equation}
The tricycle and quadcycle codes are used as a host for results shown in Fig.~\ref{fig:more_gates_and_codes}(a).

We construct the $[[202,4,6]]$ code by taking the hypergraph product (HGP) of a classical code with itself~\cite{tillich2014quantum}. The  $[11, 2, 6]$ classical code parity-check matrix is
\begin{equation}
    H=\left(\begin{smallmatrix}
        1&1&0&0&0&0&0&0&0&0&0\\
        0&1&1&0&0&0&0&0&0&0&0\\
        0&0&1&1&0&0&0&0&0&0&0\\
        0&0&0&1&1&0&0&0&0&0&0\\
        0&0&0&0&0&1&1&0&0&0&0\\
        0&0&0&0&0&0&1&1&0&0&0\\
        0&0&0&0&0&0&0&1&1&0&0\\
        0&0&0&0&0&0&0&0&1&1&0\\
        1&0&0&0&0&1&0&0&0&0&1
    \end{smallmatrix}\right).
\end{equation}
The QEC code is then the HGP of two $[11, 2, 6]$ codes, giving the parity-check matrices
\begin{equation}
    \begin{aligned}
        H_X&=\begin{pmatrix}H\otimes I_{11}&I_9\otimes H^{\mathsf T}\end{pmatrix},\\
        H_Z&=\begin{pmatrix}I_{11}\otimes H&H^{\mathsf T}\otimes I_9\end{pmatrix},
    \end{aligned}
\end{equation}
where $I_s$ is the $s\times s$ identity matrix. The two qubit sets contain $11^2$ and $9^2$ qubits, respectively, giving $n=202$. The hypergraph product encodes four logical qubits at distance six.

Lastly, we consider the $[[256,68,12]]$ pair-partition construction of Refs.~\cite{okada2026pair, maskara2026efficient}. 
The parity-check matrices $H_X$ and $H_Z$ are $3\times8$ arrays of $32\times32$ cyclic permutation matrices. 
The eight column blocks give $n=8\cdot32=256$ physical qubits. Every check acts on eight qubits, and each qubit participates in three checks of each Pauli type. Both check matrices have rank $94$.

\section{Finding embeddings}\label{app:finding_embeddings}

Finding an embedding requires choosing both the locations of the small-code qubits and the initial states of the remaining host qubits. 
The physical qubits in the larger lattice $\mathcal{Q}_{\mathrm{host}} \setminus \mathcal{Q}_{\mathrm{emb}}$ are prepared in $|0\rangle$, $|+\rangle$, Bell pairs $(|00\rangle+|11\rangle)/\sqrt{2}$, or three-qubit Greenberger--Horne--Zeilinger (GHZ) states \hbox{$(|000\rangle+|111\rangle)/\sqrt{2}$ or $(|{+}{+}{+}\rangle+|{-}{-}{-}\rangle)/\sqrt{2}$}. 
The qubit assignments determine which logical operators continue into the host and which measurement outcomes can detect errors during escape. 
We first formalize the conditions discussed in Sec.~\ref{sec:embedding_conditions}.

\subsection{Formalizing embedding conditions}

Finding an embedding requires choosing both the locations of the small-code qubits $\mathcal{Q}_{\mathrm{emb}}$ and the initial states of the remaining host qubits $\mathcal{Q}_{\mathrm{host}} \setminus \mathcal{Q}_{\mathrm{emb}}$, which we call outside qubits.
Each outside qubit is prepared in $|0\rangle$ or $|+\rangle$, or as part of a Bell pair $(|00\rangle+|11\rangle)/\sqrt{2}$ or of a three-qubit GHZ state, either $(|000\rangle+|111\rangle)/\sqrt{2}$ or $(|{+}{+}{+}\rangle+|{-}{-}{-}\rangle)/\sqrt{2}$.
We first formalize the conditions discussed in Sec.~\ref{sec:embedding_conditions} and then describe two methods for finding assignments that satisfy them.
The Python framework for numerically finding embeddings as described in this appendix is available at~\url{https://github.com/FriederikeButt/EmbeddingFinder}.

\subsection{Formalizing embedding conditions}

We embed $m$ copies of a small CSS code $\mathcal{C}_{\mathrm{emb}}$ with parameters $[[n_Q,1,d_Q]]$ into an $[[n,k,d]]$ CSS host code with $X$- and $Z$-type check matrices $H_X$ and $H_Z$ and stabilizer group $\mathcal{S}_{\mathrm{host}}$.
We define $\mathcal{S}_{\mathrm{lattice}}$ as the stabilizer group of the initial state of the host lattice. 
It is generated by the stabilizers of the small-code copies together with the stabilizers of the initial states of the outside qubits. The latter are $X_j$ for a qubit $j$ in $|+\rangle$, $Z_j$ for a qubit $j$ in $|0\rangle$, $X_jX_l$ and $Z_jZ_l$ for qubits $j,l$ in a Bell pair, and so on.

Our first condition is logical alignment: each small-code logical operator must extend to a host-code logical operator. For example, an extension of the embedded logical $\overline{X}$ operator may act on a qubit in $|+\rangle$ or, for instance, on both qubits of a Bell pair, such that the encoded logical information is preserved. The extended $\overline{X}$ and $\overline{Z}$ operators of each copy must anticommute with each other and commute with the logical Pauli operators of the other copies. These conditions are checked by taking inner products modulo 2 of the binary vectors that specify the supports of the respective logical Pauli operators.

Let $\mathcal{V}_X$ and $\mathcal{V}_Z$ denote the binary vector spaces spanned by the supports of the $X$- and $Z$-type stabilizers in $\mathcal{S}_{\mathrm{lattice}}$.
Let $\ell_{X,t}$ and $\ell_{Z,t}$ denote the support vectors of the logical $X$ and $Z$ operators of small-code copy $t$ with zeros on all other host qubits.
Logical alignment requires that there exist host logical representatives $x_t$ and $z_t$ satisfying
\begin{equation}
    \begin{aligned}
        x_t&\in\ell_{X,t}+\mathcal{V}_X,
        & H_Zx_t&=0,\\
        z_t&\in\ell_{Z,t}+\mathcal{V}_Z,
        & H_Xz_t&=0,\\
        x_t^{\mathsf T}z_u&=\delta_{tu}
        & \forall t,u\in\{1,\dots,m\}.
    \end{aligned}
\end{equation}
The first two extend each small-code logical operator by elements of $\mathcal{S}_{\mathrm{lattice}}$ while requiring commutation with the host checks. The last line states that anticommutation within each logical pair and commutation between different copies are preserved.

Our second condition demands that a subset of stabilizers be preserved when escaping from the small codes into the host code.
The deterministic escape detectors are the stabilizers that are preserved during escape, $\mathcal{S}_{\mathrm{lattice}} \cap \mathcal{S}_{\mathrm{host}}$, that is, the elements of $\mathcal{S}_{\mathrm{lattice}}$ that are also products of host checks. Their supports span
\begin{equation}
    \mathcal{D}_X=\mathcal{V}_X\cap\operatorname{row}(H_X),
    \qquad
    \mathcal{D}_Z=\mathcal{V}_Z\cap\operatorname{row}(H_Z),
\end{equation}
where $\operatorname{row}(H)$ denotes the row space of $H$.

Our third condition concerns the $k-m$ host logical qubits that do not map to an embedded code, which we call spectators. The embedding requires all spectators to be prepared in $|\overline{+}\rangle$. We impose this requirement through
\begin{equation}
    \dim\!\left(\mathcal{V}_X\cap\ker H_Z\right)
    -\dim\mathcal{D}_X=k-m.
\end{equation}
The first term counts the independent initial $X$-type stabilizers that commute with host $Z$ checks. Subtracting the deterministic host stabilizers leaves the number of independent spectator logical operators with a fixed $+1$ eigenvalue. These spectator logical operators provide additional detectors.

Finally, we require a minimum escape distance $d_{\mathrm{esc}}$. Let $D_X$ be a matrix whose rows span $\mathcal{V}_X\cap\ker H_Z$, that is, the deterministic $X$-type escape detectors together with the spectator logical operators. 
A $Z$ error with support vector $e$ flips the target logical operator $x_t$ when $x_t^{\mathsf T}e=1$. We require every such error of weight below $d_{\mathrm{esc}}$ to flip a detector:
\begin{equation}
    x_t^{\mathsf T}e=1
    \quad\Rightarrow\quad
    D_Xe\neq0
    \quad \forall e \text{  with } 1\leq |e|<d_{\mathrm{esc}}.
\end{equation}
This condition applies to every target logical operator; the spectator logical $X$ operators are themselves rows of $D_X$, so errors that flip them are always detected. 
We impose the corresponding condition for $X$ errors using the target logical operators $z_t$ and the analogously defined matrix $D_Z$.
To check these conditions, we enumerate all Pauli errors of weight below $d_{\mathrm{esc}}$ in the code-capacity setting and identify those that flip a logical value.

\subsection{Symmetry ansatz and SAT solver}
Before searching for the qubit assignment on the full host lattice, we choose a symmetry ansatz to restrict the search space.
This approach has been used in previous work on quantum-code searches with prescribed permutation symmetries~\cite{beigi2013symmetries}.
We first identify \emph{automorphisms} of the host code~\cite{grassl2013leveraging}, which are permutations of the physical qubits that map the stabilizer group onto itself and therefore preserve the code.
We then search for an embedding that is invariant under a chosen automorphism $g$.

The region occupied by an embedded code must be a union of complete cycles of $g$: whenever the region contains a qubit, it must also contain every qubit reached by repeatedly applying $g$. The region is then mapped onto itself by each application of $g$; every qubit returns to its original position after a full cycle. With several small-code copies, $g$ may instead exchange entire copies.
The state preparation of the outside qubits must respect the same symmetry: qubits within each cycle have the same preparation type, Bell pairs map to Bell pairs, and GHZ states map to GHZ states of the same type. The small-code qubit assignment and the preparation-type, Bell-pair, and GHZ labels are chosen jointly.

\begin{examplebox}
\textbf{For the $[[7, 1, 3]]$ color code in BB72,} we use an order-three automorphism. We choose the seven-qubit region to contain one fixed qubit (the central qubit) and two complete three-qubit cycles (orbits under $120^\circ$ rotations). The color-code qubits are assigned to these sites such that the permutation also preserves the stabilizer group of the $[[7, 1, 3]]$ code.
\end{examplebox}

The chosen symmetry and small-code region define one search instance; the assignment of small-code qubits within the region and the preparation labels of the outside qubits are the variables. 
In the SAT approach, we encode the preparation choices and embedding requirements as Boolean constraints, which we solve with \texttt{Kissat}~\cite{biere2020cadical}. The Boolean variable $p_i^a$ indicates whether outside qubit $i$ has preparation type $a$, $\beta_{ij}=\beta_{ji}$ indicates whether outside qubits $i$ and $j$ form a Bell pair, and $\gamma^{\sigma}_{ijk}$, symmetric in its indices, indicates whether outside qubits $i$, $j$, and $k$ form a GHZ state of type $\sigma$, where $\sigma$ labels the two GHZ states introduced above. We require
\begin{equation}
    \sum_{a\in\mathcal{A}}p_i^a=1,
    \quad
    \sum_{j\neq i}\beta_{ij}=p_i^{\mathrm{B}},
    \quad
    \sum_{\{j,k\}\not\ni i}\gamma^{\sigma}_{ijk}=p_i^{\mathrm{G}_\sigma},
\end{equation}
where $\mathcal{A}$ contains the allowed preparation types $|0\rangle$, $|+\rangle$, $\mathrm{B}$, and $\mathrm{G}_\sigma$; here $\mathrm{B}$ denotes Bell-pair membership and $\mathrm{G}_\sigma$ denotes membership in a GHZ state of type $\sigma$.
Each qubit thus receives exactly one preparation type, each Bell-pair qubit receives exactly one partner, and each GHZ-state qubit receives exactly two partners.
In searches without GHZ states, we set all $\gamma^{\sigma}_{ijk}=0$. GHZ states are only added to the search space when no embedding is found using only Bell pairs within the chosen time limit.

The chosen symmetry requires identical preparation types on each permutation cycle and maps Bell pairs to Bell pairs and GHZ states to GHZ states. We enforce this with equality constraints between the Boolean variables. For the host permutation $g$ and the corresponding small-code permutation $\pi$, we require
\begin{align}
    p^{a}_{g(i)}&=p^{a}_{i},\qquad
    \beta_{g(i)g(j)}=\beta_{ij},\\
    \gamma^{\sigma}_{g(i)g(j)g(k)}&=\gamma^{\sigma}_{ijk},\qquad
    y_{g(i)\,\pi(v)}=y_{iv},
\end{align}
where $y_{iv}=1$ if host qubit $i$ carries small-code qubit $v$ and $y_{iv}=0$ otherwise.
The solver returns any assignment that satisfies all constraints. If no assignment is found within the time limit, we move on to the next symmetry.

\subsection{Annealing}
Previous work has used simulated annealing to search for CSS codes with an objective based on the code distance and the number of minimum-weight logical operators~\cite{perlin2026quantum}.
In our annealing approach, we start from a full assignment, which can be generated randomly or obtained from a previously found embedding.
In each annealing step, we modify a small part of the current assignment by changing preparation bases, forming or breaking Bell pairs, or changing the sites occupied by small-code qubits.
After each change, we check logical alignment and determine the set of escape detectors.
We then enumerate low-weight Pauli errors and count those that change a protected logical value without flipping any detector.
We guide the annealing search by evaluating the cost
\begin{equation}
    C_{\mathrm{anneal}}
    = \sum_{w = 1}^{d_{\mathrm{esc}}-1} \lambda_w N_w,
\end{equation}
where $N_w$ denotes the number of Pauli errors of weight $w$ that change a logical value without flipping any detector.
The positive weights $\lambda_w$ set the relative contributions of undetected errors of weight $w<d_{\mathrm{esc}}$.
The cost $C_{\mathrm{anneal}}$ vanishes when the detectors detect every harmful error of weight $w<d_{\mathrm{esc}}$.
Hard constraints, such as logical alignment, restrict the allowed assignments: the search excludes any assignment that violates them, regardless of its cost. 

Let $\Delta C_{\mathrm{anneal}}$ denote the change in cost caused by a proposed modification. We always accept modifications that satisfy the hard constraints and do not increase the cost.
We accept a proposed cost increase $\Delta C_{\mathrm{anneal}}>0$ with probability
\begin{equation}
    p_{\mathrm{accept}}=\exp\!\left(-\frac{\Delta C_{\mathrm{anneal}}}{\tau}\right),
\end{equation}
where $\tau>0$ is the annealing temperature. We slowly decrease $\tau$, making larger cost increases progressively less likely to be accepted.

The SAT approach encodes the embedding conditions exactly and, given enough time, finds an embedding if one exists within the chosen symmetry ansatz. It finds embeddings quickly for small instances but becomes computationally demanding for larger hosts.
Simulated annealing searches these larger instances more efficiently.
Note that an unsuccessful annealing run or a SAT timeout does not rule out the existence of an embedding.

\subsection{Limitations of the embedding construction}\label{app:limitations}
In this subsection, we collect necessary conditions that limit the number of small-code copies that can be embedded in one host.

We consider $m$ copies of the code $[[n_Q,1,d_Q]]$ embedded in a host code $[[n,k,d]]$. Each copy occupies a separate set of physical qubits and is mapped to an independent host logical qubit. The number of copies therefore satisfies
\begin{equation}
    m  \cdot n_Q \leq n,\qquad m\leq k.
    \label{eq:embedding_packing_bound}
\end{equation}
These conditions ensure that there are sufficiently many physical and logical qubits, but they do not guarantee the existence of an embedding. The remaining $k-m$ logical qubits are spectators and must also be protected up to the target escape distance.

Escape cannot detect a logical error already present in a small code, because this error commutes with all small-code stabilizers. A weight-$d_Q$ logical error that changes the resource state therefore bounds the escape distance by
\begin{equation}
    d_{\mathrm{esc}}\leq d_Q.
\end{equation}
Increasing the host distance does not remove this limitation. Faults during gates and measurements can further reduce the circuit-level fault distance, which we verify separately.

The $n-m \cdot n_Q$ outside qubits support the extensions of the small-code logical operators and stabilizers into the host lattice. 
More copies leave fewer outside qubits whose preparations can be chosen to satisfy the embedding conditions formulated above.
We observe a competition between the number of small-code copies, the number of free outside qubits, and the escape distance, but we have not established a general bound on the number of copies beyond Eq.~\eqref{eq:embedding_packing_bound}.

\section{Numerical methods}\label{app:numerical_methods}

\subsection{Noise model}

When performing Monte Carlo simulations, we model gate faults by applying an ideal operation followed by a stochastic Pauli error. The single- and two-qubit depolarizing channels are
\begin{align}
    \mathcal{E}_1(\rho)
    &= (1-p_1)\rho
    + \frac{p_1}{3}\sum_{E_1\in\mathcal{P}_1} E_1\rho E_1,
    \label{eq:depol}\\
    \mathcal{E}_2(\rho)
    &= (1-p_2)\rho
    + \frac{p_2}{15}\sum_{E_2\in\mathcal{P}_2} E_2\rho E_2. \nonumber
\end{align}
The error sets contain the non-identity single- and two-qubit Pauli operators,
\begin{align}
    \mathcal{P}_1 &= \{X,Y,Z\},\\
    \mathcal{P}_2 &= \{I,X,Y,Z\}^{\otimes 2}\setminus\{I\otimes I\},\nonumber
\end{align}
Each channel applies an error chosen uniformly from its error set with total probability $p = p_1 = p_2$.
We model faulty preparation in $|0\rangle$ or $|+\rangle$ by an $X$ or $Z$ error after initialization, respectively, with probability $p$. 
We model faulty measurements by flipping the recorded outcome with probability $p$.
Bell and GHZ states are prepared using noisy initialization and gate operations. We neglect noise on idling physical qubits in all our simulations unless stated otherwise.

\subsection{Logical error and cost}\label{app:logical_error_cost}

We evaluate the logical error rates and the spacetime cost in all presented protocols. 
A state is only accepted if all postselected cultivation, escape, spectator, and flag checks pass. 
The final decoding of the output state uses only consumption and final syndrome records for correction, and every run is accepted at that stage~\cite{mehta2026practical}. 
We define the logical error rate (LER) $\varepsilon$ as the probability of an incorrect decoded output,~i.e. a failure $F$, conditioned on acceptance $A$
\begin{equation}
    \varepsilon = \Pr(F\mid A)
    =\frac{\Pr(F\cap A)}{\Pr(A)}.
\end{equation}
For each protocol, we report the largest error on any data target logical qubit. 
For gates acting on multiple logical qubits, such as CS, C$Z$, or CC$Z$, we report the joint target error, the probability that any of the two (three) target logical qubits carries a logical error.

We measure cost as the expected spacetime volume per accepted resource state, including discarded attempts~\cite{gidney2024magic,sahay2026fold}. 
We count factory and auxiliary qubits from their initialization up to their individual measurement and include idle layers. 
More specifically, we compute the cost per accepted state as
\begin{equation}
    \text{cost}
    = \frac{\text{mean volume per attempt}}
    {\text{acceptance}\times\text{\# resource states}}.
\end{equation}
The mean volume includes discarded attempts, and the number of resource states per run refers to an accepted run. 
The total cost of a gate, and not only resource-state preparation, includes consumption. 
In our scheme, the transversal consumption adds another $2n/m$ qubit-layers per output state, where $n$ is the host block size and $m$ is the number of resource states produced per accepted run. 
The $n$ host qubits contribute one layer for the transversal $\overline{\mathrm{CNOT}}$ and one for their destructive measurement, giving $2n$ qubit-layers shared by the $m$ output states. 

\begin{figure*}[!tb]
    \centering
    \includegraphics[width=\linewidth]{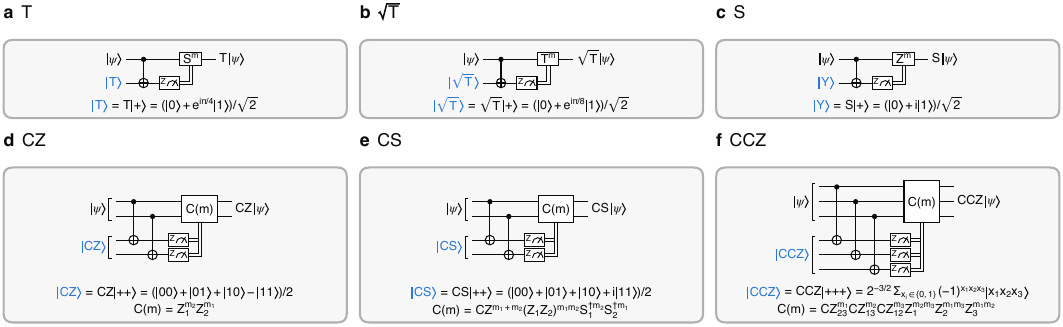}
        \caption{\justifying \textbf{Circuits for consumption of resource states. }The respective gate operation (a) T, (b) $\sqrt{\mathrm{T}}$, (c) S, (d) C$Z$, (e) CS and (f) CC$Z$ is applied to the target qubit in an arbitrary state $|\psi\rangle$. Each gate is implemented by applying CNOT gates between the data register and a factory register initially prepared in the respective resource state. The factory block is measured in the $Z$ basis. The measurement outcomes determine the feedback operation to be applied to the data-qubit register. }
    \label{fig:transversal_injections}
\end{figure*}

\subsection{Simulation of non-Clifford operations}\label{app:simulation_non_Cliffords}

We perform two types of numerical simulations to estimate the performance of our protocols.

First, we verify the fault distance of each circuit that may include non-Clifford gates. The fault distance $d_f$ is the smallest number of faults that can produce an accepted logical error after decoding. 
Our exhaustive checks enumerate combinations of fault locations and Pauli errors up to the specified fault weight $d_f -1$~\cite{aliferis2006threshold}. 
We simulate the small-code preparation with state vectors, which retain complex amplitudes. 
This part of the simulation only includes the qubits of the small embedded code. 
We then decompose the output state into syndrome sectors, which can be understood as copies of the codespace that are shifted by a Pauli error into an orthogonal subspace~\cite{sahay2026fold}. 
Each sector retains its probability weight and logical amplitudes. 

More specifically, there are $2^{n-k}$ subspaces of fixed stabilizer eigenvalues of the small code. Each subspace differs from the codespace by a Pauli $E_s$ and has syndrome $s$. 
At the point where the non-Clifford part ends, each sector is replaced by its Pauli error $E_s$ and its logical state
\begin{align}
    \ket{\psi_{\mathrm{out}}} = \sum_s E_s\,(\alpha_s|\overline{0}\rangle+\beta_s|\overline{1}\rangle). 
\end{align}
Each Pauli $E_s$ is propagated through the remaining Clifford escape and consumption circuits using stabilizer tableaux. Finally, we combine the resulting logical Pauli branch with the amplitudes $(\alpha_s,\beta_s)$~\cite{sahay2026fold, aaronson2004improved} by summing up their individual contributions. 
We then apply the decoder and evaluate the decoded target and spectator errors. 
Similar methods for simulating non-Clifford circuits efficiently have been proposed for simulating magic-state preparation~\cite{xiao2026efficient, de2026efficiently, surti2026efficient}.

The real-gate checks described above establish fault-distance bounds. 
We additionally perform Monte Carlo sampling to estimate logical error rates using Clifford stand-ins that allow efficient sampling with \texttt{Stim}~\cite{gidney2021stim, gidney2024magic, sahay2026fold}. In these simulations, we replace the non-Clifford operations T and $\sqrt{\mathrm{T}}$ by S, CS by C$Z$, and CC$Z$ by the identity, while retaining the corresponding noise channels. 

For example, the stand-in for the logical $\ket{\mathrm{T}}$ state is \hbox{$|Y\rangle=(|0\rangle+i|1\rangle)/\sqrt{2}$}, and a logical $\overline{Y}$ measurement detects residual $\overline{X}$ and $\overline{Z}$ errors. 
The stand-in error is the probability that the decoded logical $Y$ outcome is incorrect due to a residual logical error $R$, conditioned on acceptance $A$
\begin{equation}
    \varepsilon_Y
    =\Pr\!\left(R\in\{\overline{X},\overline{Z}\}\mid A\right)
    =p_{\overline{X}}+p_{\overline{Z}}.
\end{equation}
We can analogously calculate the conditional residual error rate of the $|\overline{\mathrm{T}}\rangle$ state
\begin{equation}
    \varepsilon_\mathrm{T}
    = p_{\overline{Z}}+\tfrac12\left(p_{\overline{X}}+p_{\overline{Y}}\right)
    = \varepsilon_Y-\tfrac12\left(p_{\overline{X}}-p_{\overline{Y}}\right).
\end{equation}
The stand-in thus overestimates this contribution, because $\varepsilon_Y \geq \varepsilon_\mathrm{T}$ when $p_{\overline{X}} \geq p_{\overline{Y}}$. 

To verify this assumption, we computed the real-T LER for one $[[7,1,3]]$ code embedded in BB72 using a statevector simulation as described above. 
The estimates at $p=10^{-3}$ are $\varepsilon_\mathrm{T}=(1.49\pm0.06)\times10^{-6}$ and $\varepsilon_Y=(2.61\pm0.15)\times10^{-6}$ on the same samples.

\subsection{Most-likely-error decoding and error estimation}\label{app:ml_decoding}

We describe each circuit by a detector error model. The model specifies independent error events $j$ with probabilities $p_j$ and records which detectors and logical observables each event flips. A fault set $E$ contains distinct error events and has weight $|E|$. Its relative probability is
\begin{equation}
    s(E)=\prod_{j\in E}\frac{p_j}{1-p_j}.
\end{equation}
We denote the detector outcomes produced by $E$ by $h(E)$ and its logical flips by $o(E)$. Acceptance requires all postselected detector outcomes to be zero. 

\begin{figure*}[!tb]
    \centering
    \includegraphics[width=\linewidth]{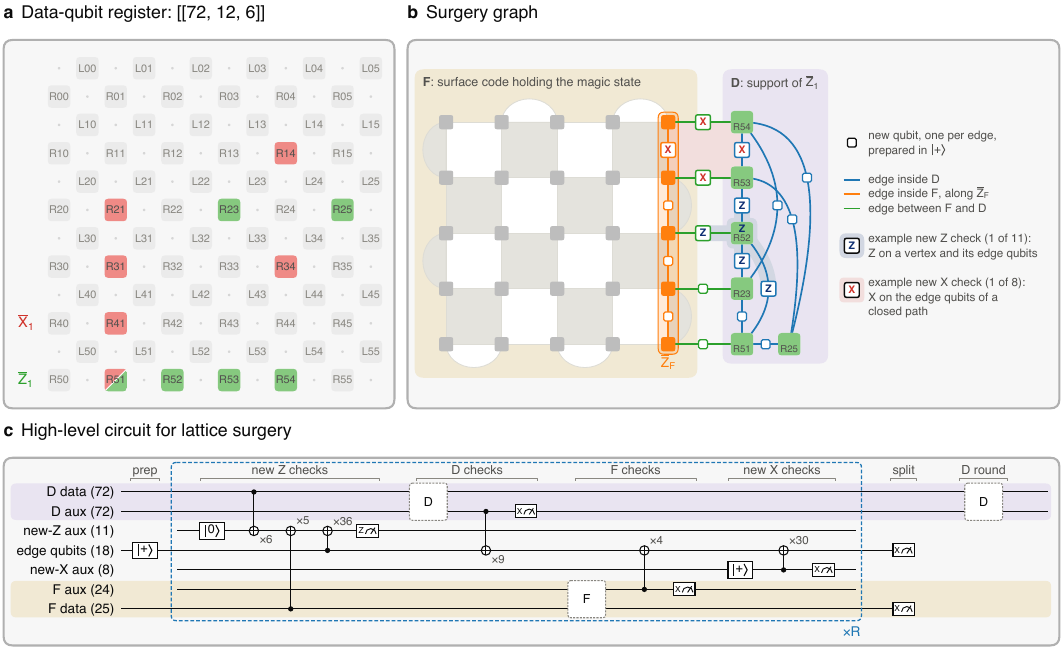}
    \caption{\textbf{Code surgery between a surface-code factory and a bivariate bicycle code $[[72, 12, 6]]$ data register.} (a) Physical representatives of the selected BB72 logical operators $\overline{Z}_1$ (green) and $\overline{X}_1$ (red). 
    (b) Surgery graph for measuring $\overline{Z}_1\overline{Z}_F$, where $F$ is a distance-five surface code holding the resource state. The blue rectangular vertices on the right represent the six qubits supporting $\overline{Z}_1$ and the orange vertices on the left correspond to the five boundary qubits supporting $\overline{Z}_F$. Each edge carries an additional qubit prepared in $|+\rangle$. The highlighted examples show a new $Z$ check acting on vertex qubit R52 and its incident edge qubits, and a new $X$ check acting on the edge qubits on a closed path. 
    (c) High-level measurement sequence. Each of the $R$ merged-stabilizer extraction rounds measures the eleven new $Z$ checks, the checks of both code blocks with the affected $X$ checks extended onto edge qubits, and the eight new $X$ checks. The split measures the edge qubits and factory data qubits destructively in the $X$ basis. Finally, $d_f$ noisy stabilizer extraction rounds follow on the BB72 register. }
    \label{fig:lattice_surgery}
\end{figure*}

We use a most-likely-error (MLE) decoder~\cite{harris2020decoding, aghababaie2025tesseract}. The decoder receives the full syndrome $h$ and identifies the most probable compatible fault set
\begin{equation}
    \hat E(h)
    =\operatorname*{arg\,max}_{E:\,h(E)=h}s(E)
    =\operatorname*{arg\,min}_{E:\,h(E)=h}
    \sum_{j\in E}\ln\frac{1-p_j}{p_j}.
\end{equation}
The decoder then applies the logical correction specified by $o(\hat E(h))$. A logical error occurs when this correction differs from the logical action of the actual fault set.
Different fault sets can produce the same syndrome and logical action. The MLE decoder selects the single most probable fault set. 
We perform subset sampling~\cite{li2017fault, heussen2024dynamical} to resolve rare failures while including contributions beyond the leading order. 

\section{Consumption of host states}\label{app:transversal_consumption}

Figure~\ref{fig:transversal_injections} shows the circuits for the application of T, $\sqrt{\mathrm{T}}$, S, C$Z$, CS and CC$Z$ by consuming resource states. In our protocol, these circuits are executed fully transversally between two separate qLDPC blocks after the preparation of the respective resource state.

\subsection{Code surgery}\label{app:lattice_surgery}

Code surgery~\cite{horsman2012surface,cross2024improved} provides an interface between logical qubits encoded in separate blocks. It can be used to consume magic states in order to apply addressable logical  gates in high-rate qLDPC codes~\cite{yoder2025tour}. 
Here, a joint logical Pauli operator is measured by temporarily joining two code patches along the relevant logical representatives.
Subsequently, the patches are separated again by destructively measuring the factory register. 
This procedure is equivalent to applying a logical $\overline{\mathrm{CNOT}}$ gate and measuring the factory register in the $Z$ basis. 

\begin{figure*}[!tb]
    \centering
    \includegraphics[width=\linewidth]{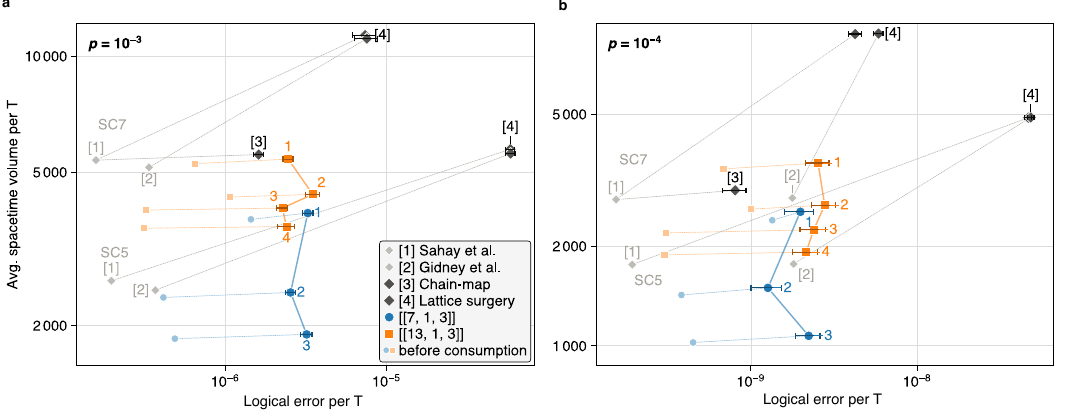}
    \caption{\justifying \textbf{Parallel preparation and consumption of logical $\ket{\overline{\mathrm{T}}}$ states in the $[[72,12,6]]$ bivariate bicycle code at $p = 10^{-3}$ and $p = 10^{-4}$.} We prepare magic states \hbox{$|\overline{\mathrm{T}}\rangle = (|\overline{0}\rangle + e^{i \pi / 4} |\overline{1}\rangle)/\sqrt{2}$} in up to three $[[7,1,3]]$ color codes (blue circles) and four $[[13,1,3]]$ surface codes (orange squares). Numbers beside the points indicate the number of states produced host block. Lighter-colored symbols show cost and error for magic-state preparation alone without consumption; darker symbols include consumption on a BB72 data register and $d_f$ subsequent noisy error-correction rounds. The shown LER is the largest conditional single-target error~(App.~\ref{app:ml_decoding}). Benchmark [1] uses surface-code cultivation~\cite{sahay2026fold}, and [2] uses color-code cultivation~\cite{gidney2024magic}, followed by transfer to a surface code and either code-surgery consumption [4] or a chain-map $\overline{\mathrm{CNOT}}$ [3]. }
    \label{fig:App_T_in_BB72}
\end{figure*}

Specifically, we construct an interface between a surface-code patch $F$ holding a magic state $|\overline{\mathrm{T}}\rangle$ and a BB72 data register $D$, following the logical-measurement construction of Ref.~\cite{williamson2026low}. 
Figure~\ref{fig:lattice_surgery} illustrates the distance-five surface-code example. We choose a weight-six representative of $\overline{Z}_1$ in BB72 and a weight-five boundary representative of $\overline{Z}_F$ in the surface code.
Then, we construct a graph to specify the auxiliary qubits and checks needed for their joint logical measurement. The vertices of this graph represent the six BB72 qubits supporting $\overline{Z}_1$ and the five surface-code qubits in $\overline{Z}_F$. 

Each $X$ check that overlaps with the selected logical support on exactly two qubits gets an additional edge in the graph that connects those two qubits. 
This gives nine edges in BB72 (blue) and four along the surface-code boundary (orange), as shown in Fig.~\ref{fig:lattice_surgery}(b). We add five edges between the two code blocks (green) to connect them into a single measurement graph. The graph therefore has eleven vertices and eighteen edges.
We place an additional auxiliary qubit on each edge and prepare it in $|+\rangle$. For each original data qubit $v$ in the graph, we introduce a new $Z$ check that acts on this qubit and on the auxiliary qubits on all edges meeting at $v$.

Each edge qubit belongs to the two checks associated with its endpoints. Multiplying all new $Z$ checks therefore applies $Z$ twice to every edge qubit, giving $Z^2=I$. Each original data qubit appears only once in the product. The remaining operator is thus $\overline{Z}_1\overline{Z}_F$, so the product of the ideal check outcomes gives the joint logical parity. 
We additionally introduce new $X$ checks on the auxiliary edge qubits, which detect $Z$ errors on the edge qubits. 
Each new $X$ check follows a closed path in the graph and applies $X$ to the auxiliary qubit on every edge along this path. 
The connected surgery graph has eighteen edges and eleven vertices, giving $8$ independent closed paths corresponding to auxillary $X$ checks.

Each surgery round measures all checks of the temporary merged code: the BB72 and surface-code checks, including the eleven new $Z$ checks and eight new $X$ checks. 
Thirteen $X$ checks of BB72 that act on two qubits of $\bar{Z}_D$ or $\bar{Z}_F$ would anticommute with the new $Z$ checks, so each of these $X$ checks is extended by the edge qubit joining those two qubits. 
We measure all checks for $R$ rounds, as illustrated in Fig.~\ref{fig:lattice_surgery}(c).
Finally, we measure the edge qubits and all surface-code data qubits destructively in the $X$ basis. The decoded outcomes determine the required Pauli corrections, which are tracked classically. A decoded joint-parity outcome $(-1)^m$ additionally requires the Clifford correction $\overline{\mathrm{S}}_1^m$. 
Together, these steps consume the prepared state and apply $\overline{\mathrm{T}}_1$ while preserving the other eleven logical qubits. 
Our comparison uses $R=5$ for the distance-five surface code and $R=6$ for the analogous distance-seven construction. 
\subsection{Chain-map CNOT}\label{app:chainmap_cnot}

We construct a logical $\overline{\mathrm{CNOT}}$ between a distance-seven surface-code patch and BB72 as an additional benchmark for magic-state consumption. 
We follow the chain-map framework~\cite{huang2023homomorphic, benhemou2026automated} for constructing logical $\overline{\mathrm{CNOT}}$ circuits between two different CSS codes. 

The physical circuit consists of CNOT gates between selected pairs of qubits in the two blocks. 
A binary matrix specifies the CNOT pairs, and the \emph{chain-map conditions} require the circuit to map stabilizers to products of stabilizers. 
This condition ensures that the joint codespace is preserved. 
Additional constraints specify the desired logical action, allowing the circuit to couple the surface-code logical qubit to one logical qubit of BB72 while preserving the other eleven~\cite{benhemou2026automated}.

We construct a chain-map $\overline{\mathrm{CNOT}}$ between the logical qubit in a rotated $[[49,1,7]]$ surface-code patch and one logical qubit encoded in the BB72 code. The BB72 qubits act as controls and the surface-code qubits as targets. 
The resulting circuit contains 128 CNOT gates arranged in four layers. 
Each layer contains gates on disjoint qubit pairs, and each qubit participates in at most four CNOTs. The circuit is published 
We verify fault distance with the methods detailed in App.~\ref{app:numerical_methods}.
We also searched for a corresponding circuit using a distance-five $[[25,1,5]]$ surface-code patch. 
We did not find an instance that passed the required fault-tolerance checks within this search. 
We therefore include only the distance-seven patch in our chain-map implementation benchmark. 
Our unsuccessful distance-five search does not rule out other implementations.

\begin{figure*}[!tb]
    \centering
    \includegraphics[width=\linewidth]{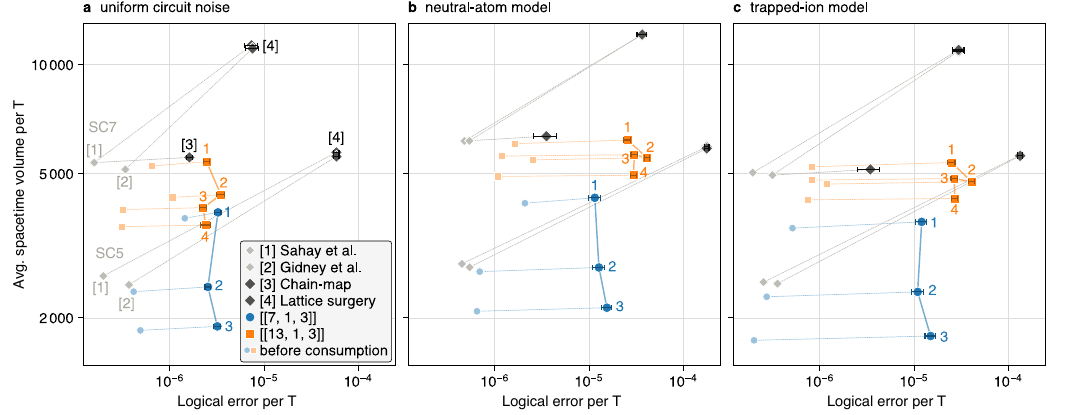}
    \caption{\justifying \textbf{$\overline{\mathrm{T}}$ gates in $[[72, 12, 6]]$ under hardware-inspired noise.} Average spacetime cost and LER per $\overline{\mathrm{T}}$ gate for (a) uniform circuit noise with $p = 10^{-3}$, (b) a neutral-atom noise model, and (c) a trapped-ion model. We use physical error rates as specified in Tab.~\ref{tab:hardware_noise}. Blue circles and orange squares denote embeddings of $[[7,1,3]]$ and $[[13,1,3]]$ codes, respectively; numbers indicate the number of embedded copies. Lighter markers show preparation alone, and darker markers include consumption. 
    We compare to magic-state cultivation~[1-2] followed by consumption by means of chain-map gates [3] and code surgery [4]. }
    \label{fig:T_BB72_hardware_noise}
\end{figure*}

\section{Additional data}
\label{app:additional}

\subsection{Parallel $\overline{\mathrm{T}}$ gates in $[[72, 12, 6]]$ at $p = 10^{-4}$}\label{app:parallel_Ts_appendix}

Figure~\ref{fig:App_T_in_BB72} shows the average spacetime cost and LER of $\overline{\mathrm{T}}$ gates on the $[[72, 12, 6]]$ code at physical error rates of $p = 10^{-3}$ and $p = 10^{-4}$. We additionally show the LER after successful host-code escape, i.e. before the consumption of the magic state, in lighter colors.

\subsection{Realistic error models}\label{app:realistic_error_models}

We assess the performance of our parallel T-gate protocols under more realistic noise models. We consider a neutral-atom model inspired by Refs.~\cite{bluvstein2024logical, evered2023high} and a trapped-ion model inspired by Refs.~\cite{moses2023race, ransford2025helios}. 

Table~\ref{tab:hardware_noise} lists the error probabilities for each component in the two considered noise models. 
Single- and two-qubit gates are followed by a uniform depolarizing channel as defined in Eq.~\eqref{eq:depol} with probability $p_1$ and $p_2$, respectively. 
Measurement errors flip the recorded outcome with probability $p_\mathrm{m}$, and initialization errors prepare the orthogonal state with probability $p_\mathrm{i}$. 
Idling physical qubits undergo a $Z$ error with probability $p_\mathrm{idle}$ per circuit layer, including readout layers. 
We use the error and cost definitions of App.~\ref{app:logical_error_cost}, including consumption and $d_f$ subsequent noisy stabilizer extraction rounds. The receiving data block is fault-free before consumption. 

\begin{figure*}[!tb]
    \centering
    \includegraphics[width=\linewidth]{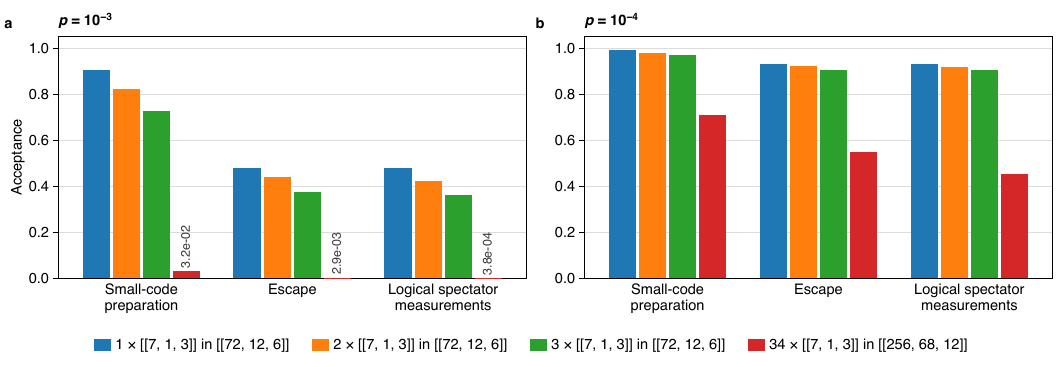}
    \caption{\justifying \textbf{Acceptance rates at different stages of magic-state preparation. }We show the acceptance rates for 1, 2, and 3 $[[7, 1, 3]]$ codes in BB72 and 34 $[[7, 1, 3]]$ codes in the ultra-high-rate code PP256 at physical error rates (a) $p = 10^{-3}$ and (b) $p = 10^{-4}$. We show the acceptance at each stage of the full protocol. First, the preparation of all small-code copies, which corresponds to steps 1--4 in the high-level scheme shown in Fig.~\ref{fig:high_level_scheme_cultivation}. Then, the escape, which includes stabilizer measurements of the host code, and, finally, the measurement of the logical spectator qubits, as illustrated in Fig.~\ref{fig:high_level_scheme_escape}. }
    \label{fig:acceptance_rates}
\end{figure*}

\begin{table}[t]
    \centering
    \caption{\textbf{Hardware-inspired noise parameters on trapped ions~\cite{moses2023race, ransford2025helios} and neutral atoms~\cite{bluvstein2024logical, evered2023high}.} Each component in the circuit introduces Pauli errors with the specified probabilities. The idle dephasing rate corresponds to a $Z$ error added to each idling qubit qubit during any operation on any other qubit.}
    \label{tab:hardware_noise}
    \begin{tabular}{lcc}
        \hline
        Error probability & Neutral atoms & Trapped ions\\
        \hline
        Two-qubit gate $p_2$ & $10^{-3}$ & $10^{-3}$\\
        Single-qubit gate $p_1$ & $2\times10^{-4}$ & $3\times10^{-5}$\\
        Measurement $p_\mathrm{m}$ & $10^{-3}$ & $10^{-3}$\\
        Initialization $p_\mathrm{i}$ & $1.5\times10^{-3}$ & $10^{-4}$\\
        Idle dephasing $p_\mathrm{idle}$ & $2\times10^{-4}$ & $2\times10^{-4}$\\
        \hline
    \end{tabular}
\end{table}

Figure~\ref{fig:T_BB72_hardware_noise} shows that the LER after consumption increases as compared to the uniform noise model, which we attribute to the additional noise on idling data qubits. The spacetime costs only changes modestly, as idling physical qubits were accounted for in the initial resource calculation. 
The circuit schedules are unchanged, so the changes in the cost arise from acceptance and discarded attempts only. 
The three-copy $[[7,1,3]]$ construction retains the lowest cost and LER per applied $\overline{\mathrm{T}}$ gate as compared to the surgery benchmarks. 
The chain-map interface continues to offer lower error at higher cost. The resource advantage of preparing several states within one host block therefore persists under realistic error models.

\subsection{Acceptance rates}\label{app:acceptance_rates}

Figure~\ref{fig:acceptance_rates} shows the acceptance rates at each stage of the full magic-state preparation protocol. We find that acceptance rate decreases with each embedded copy. For 34 copies in the ultra-high-rate PP256 code, the acceptance rate after the verification of all 34 $[[7, 1, 3]]$ codes is 4\% at a physical error rate of $p = 10^{-3}$. 
At a physical error rate of $p=10^{-4}$, the acceptance rate of 34 magic states in PP256 increases to $0.455$. 

\subsection{Logical $\overline{\mathrm{T}}$ gates in different host codes at $p = 10^{-4}$}\label{app:T_other_hosts}

\begin{figure}[!b]
    \centering
    \includegraphics[width=\linewidth]{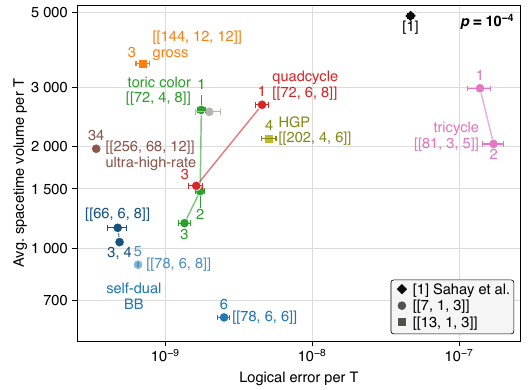}
    \caption{\justifying \textbf{Logical $\overline{\mathrm{T}}$ gates in different host codes at $p = 10^{-4}$.} We prepare logical $\ket{\overline{\mathrm{T}}}$ states in $[[7,1,3]]$ color codes (circles) and $[[13,1,3]]$ surface codes (squares). Each point includes preparation, consumption on an identically encoded data block, and $d_f$ subsequent noisy error-correction rounds. 
    Numbers beside the points indicate the number of logical states produced per accepted run. 
    Additional hosts comprise self-dual BB codes~\cite{bravyi2024high}(blue); the gross code (orange); a toric color code~\cite{bombin2006topological}
    (green); a hypergraph product code ~\cite{tillich2014quantum} (olive); a tricycle code~\cite{jacob2025single,menon2026magic} (pink), a quadcycle code~\cite{menon2026single} (red); and the pair-partition code $[[256,68,12]]$ hosting 34 seven-qubit color codes (brown). The black diamond shows the surface-code cultivation and lattice-surgery benchmark based on Ref.~\cite{sahay2026fold}. }
    \label{fig:appendix_more_host_codes}
\end{figure}

Figure~\ref{fig:appendix_more_host_codes} shows the cost and logical error of $\overline{\mathrm{T}}$ gates on a range of host codes at a physical error rate of $p = 10^{-4}$. As compared to $p = 10^{-3}$, as shown in Fig.~\ref{fig:appendix_more_host_codes}, most relative differences between data points are preserved,~i.e. the observed patterns shift to the lower left. Notably, the ultra-high-rate code $[[256, 68, 12]]$ has lower LER at comparable cost at $p=10^{-4}$. 

\section{Logical addressable Clifford operations in high-rate qLDPC codes}\label{app:clifford_factories}

\begin{figure*}[!tb]
    \centering
    \includegraphics[width=\linewidth]{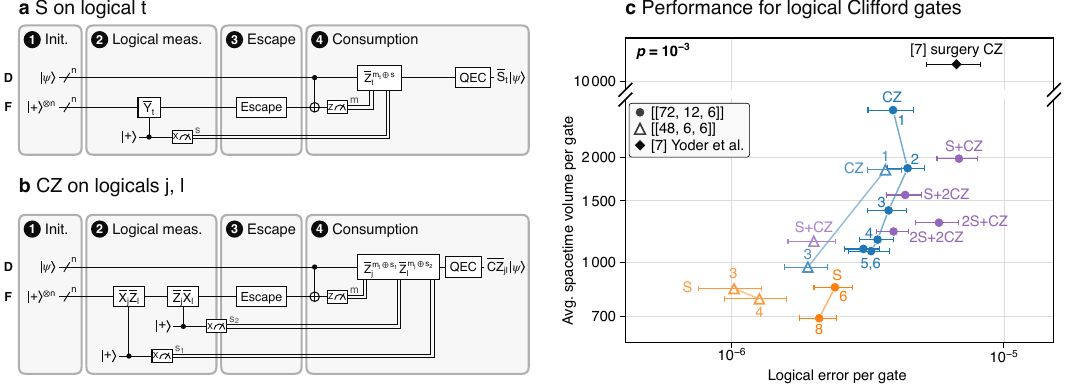}
    \caption{\justifying \textbf{Logical addressable Clifford operations in high-rate qLDPC codes. }High-level scheme of the preparation of logical states (a) $\ket{\overline{Y}}_t$ for logical gate $\overline{\mathrm{S}}$ and (b) $\overline{\mathrm{C}_jZ_l}|\overline{+}\overline{+}\rangle$ for logical gate $\overline{\mathrm{C}_jZ_l}$. 
    The factory block F starts in $|+\rangle^{\otimes n}$. 
    Measurements of $\overline{Y}_t$ or $\overline{X}_j\overline{Z}_l$ and $\overline{Z}_j\overline{X}_l$ project the host state onto the desired eigenspace, and repeating these measurements ensures a fault distance of $d_f = 3$. 
    The subsequent escape stage includes the measurement of all host-code stabilizers. Finally, a transversal $\overline{\mathrm{CNOT}}$ from data block D to F, followed by destructive measurement of the factory block in 
    the $Z$ basis, consumes the respective host state. The measurement outcomes determine Pauli corrections. $d_f$ rounds of noisy stabilizer extraction follow on D. 
    (c) Cost and LER of addressable diagonal Clifford gates at $p=10^{-3}$ for BB72 (circles) and BB48 (triangles). Numbers indicate the number of S or disjoint C$Z$ gates; purple points combine both gate types in parallel. The total cost is divided by the number of gates, for example two gates for logical operation $\overline{\mathrm{S}}_j\,\overline{\mathrm{C}_l Z_m}$. For each C$Z$ gate, we report the joint error probability that at least one of the two tested logical observables has an incorrect decoded outcome. For several C$Z$ gates, we report the largest of these pairwise error probabilities. The black diamond is our lattice-surgery C$Z$ benchmark~[7].}
    \label{fig:Cliffords_in_BB}
\end{figure*}

In this appendix, we present a new route to addressable logical Clifford gates in high-rate codes. Instead of embedding a full small code, we prepare the required state directly in the host lattice by means of repeated logical measurements. 
We initialize the physical qubits of a factory block in $|+\rangle$ and measure logical Pauli operators that project the state into the desired subspace.

The state $\overline{\mathrm{C}_jZ_l}|\overline{++}\rangle_{jl}$ is the simultaneous $+1$ eigenstate of the two commuting operators $\overline{X}_j\overline{Z}_l$ and $\overline{Z}_j\overline{X}_l$. Measuring both these operators projects the state onto the target $\overline{\mathrm{C}_jZ_l}|\overline{++}\rangle_{jl}$. 
The logical-measurement circuit must detect errors introduced by these measurements and by the escape into the host code. 
Simply repeating the same logical measurement does not preserve the fault distance, because a single fault on an auxiliary qubit can propagate to several factory qubits and affect subsequent recorded logical-measurement outcomes. 
We instead measure multiple stabilizer-equivalent representatives of the respective logical operators with flag qubits~\cite{chao2018quantum}.

We measure both logical operators $\overline{X}_j\overline{Z}_l$ and $\overline{Z}_j\overline{X}_l$ once, followed by a round of stabilizer measurements to fully initialize the host code, and two additional logical measurement. 
Scheduling the later measurements after the first host-check round is required because an error introduced before the first host-check round is not detected in the initially random syndrome. 
We choose fully disjoint supports for the two later representatives of each C$Z$ operator to prevent a single data-qubit error from affecting both measurements. 
We use flag qubits~\cite{chao2018quantum} and repeated host checks to protect against faults that spread from a measurement auxiliary qubit to several factory qubits. 
Note that the minimum weight of a joint logical operator does not need to be the sum of the minimum weights of its two logical factors. For example, BB72 admits weight-six representatives of selected products $\overline{X}_j\overline{Z}_l$, even though each individual logical operator has minimum weight six. 

The subsequent measurement of the host-code stabilizers in the escape stage initializes the host stabilizers while preserving the encoded logical information, since the measured logical operators commute with all host stabilizers. We schedule the $Z$ checks before the $X$ checks. The first $Z$-check outcomes establish the corresponding stabilizer signs; their individual values are random and are not postselected on. 
Our construction allows us to apply several C$Z$ gates to any selected pair of logical qubits in BB72 and BB48 in parallel.

Similarly, an $\overline{\mathrm{S}}$ gate on logical qubit $j$ requires a state \hbox{$|\overline{Y}\rangle_j = (|\overline{0}\rangle + i |\overline{1}\rangle)/\sqrt{2}$}. 
We therefore measure the operator $\overline{Y}_j$ to project the initial product state onto the eigenspace of $\overline{Y}_j$. 
The logical measurement is repeated multiple times using different representations of $\overline{Y}_j$. Specifically, we measure three (five) representations of $\overline{Y}_j$ on BB72 (BB48) followed by $d_f$ rounds of stabilizer extraction to prepare states $|\overline{Y}\rangle_j$ at fault distance $d_f = 3$.

\begin{figure*}[!tb]
    \centering
    \includegraphics[width=\linewidth]{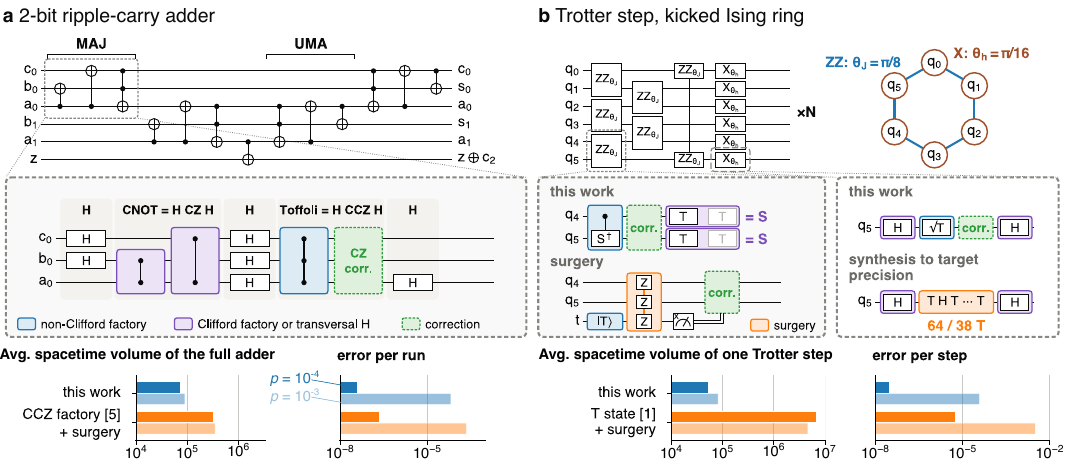}
    \caption{\justifying \textbf{Preliminary analysis of parallel embedding for small logical circuits a $[[48, 6, 6]]$ code.} 
    (a) A two-bit ripple-carry adder~\cite{cuccaro2004new, gu2026discovering} uses majority (MAJ) and un-majority-and-add (UMA) blocks to compute the sum of two binary numbers. Both implementations use four CC$Z$ (blue) and nine C$Z$ (purple) gates. Our 
    implementation uses embedded-code factories for CC$Z$ and direct resource-state preparation for C$Z$, as discussed in App.~\ref{app:clifford_factories}; the benchmark combines the CC$Z$ factory of Ref.~\cite{menon2026single} and code surgery for C$Z$ gates. Conditional C$Z$ corrections (green) following CC$Z$ consumption are included. We evaluate cost and LER at physical error rates $p = 10^{-3}$ and $p = 10^{-4}$. 
    (b) One evolution period of a six-spin kicked Ising ring with $\theta_J=\pi/8$ and $\theta_h=\pi/16$. 
    In our implementation, the pairwise $ZZ$-interactions are recompiled into CS$^\dagger$ and two T gates that amount to an S gate per qubit. 
    The benchmark~\cite{litinski2019game} implements the same rotation by consuming a $\ket{\overline{\mathrm{T}}}$ state on an auxiliary logical qubit $t$: code surgery measures $Z_iZ_jZ_t$, followed by an $X$ measurement 
    of $t$. The outcomes require the Clifford correction $e^{-i\pi Z_iZ_j/4}$ with probability $1/2$.
    The transverse global $X$ rotation can be implemented directly using the available $\sqrt{\mathrm{T}}$ gates in our framework. 
    The benchmark uses $\ket{\overline{\mathrm{T}}}$-state injection through surgery~\cite{williamson2026low, yoder2025tour} and Clifford+T synthesis~\cite{ross2016optimal}. Each synthesized $\sqrt{\mathrm{T}}$ rotation requires $38$ T gates at $p=10^{-3}$ or $64$ at $p=10^{-4}$ such that the error contribution of $\sqrt{\mathrm{T}}$ remains below the other estimated circuit errors. 
    Costs and error estimates are obtained by summing the component contributions, including conditional corrections and the synthesis error. }
    \label{fig:algorithm_compilation}
\end{figure*}

Our protocol retains the preparation-and-escape structure of the embedding protocols, but replaces the small-code preparation with measurements on selected host qubits. 
All spectator logical qubits in the factory block remain in $|\overline{+}\rangle_j$ and, therefore, act trivially on the target register during consumption using the circuit shown in App.~Fig.~\ref{fig:transversal_injections}. 

Exhaustive enumeration rules out accepted logical failures from one or two faults, establishing $d_f\geq3$ for the reported circuits. Our fault checks include the logical state preparation, consumption, and the subsequent $d_f$ noisy stabilizer extraction rounds on the data block. 
All operations are Clifford and can be simulated efficiently with \texttt{Stim}~\cite{gidney2021stim}. 

Figure~\ref{fig:Cliffords_in_BB} shows the resulting cost and LER of logical diagonal Clifford gates in BB72 and BB48 at \hbox{$p=10^{-3}$}. 
Applying several gates together shares the cost of escape and consumption. 
In BB72, eight simultaneous S gates require $\approx 700$ qubit-layers per gate at an estimated LER of $\approx 2 \times 10^{-6}$. 
Six disjoint C$Z$ gates require \hbox{$\approx 1100$} qubit-layers per gate at similar logical noise levels. 
The lattice-surgery C$Z$ benchmark requires $12\,309$ qubit-layers at a LER of $6.69\times10^{-6}$ under the same conventions. 
In comparison, our approach reduces cost by a factor of $11$ and the estimated error by a factor of $2$. Our construction additionally allows us to apply a mixture of C$Z$ and S gates in parallel by combining logical measurements of $\overline{Y}_j$, and $\overline{X}_l\overline{Z}_m$ and $\overline{Z}_l\overline{X}_m$ within the same framework. 

The preparation of several Clifford states in parallel shares the cost of escape and consumption, but adding states can require heavier logical measurements. For example, three S states in BB48  use $\overline{Y}$ representatives of weight 6--13 and require $842$ qubit-layers per gate at an estimated error of $1.02\times10^{-6}$ for $p=10^{-3}$. 
Adding a fourth state requires representatives of weight up to $17$ in the chosen logical basis and increases the summed weight of all measured logical operators from $112$ to $158$. 
In this case, the cost per gate decreases, while the error rises. The three-output construction is therefore the practical compromise between cost and error.

\section{Logical near-term algorithms}\label{app:adder_and_ising}

The two-bit ripple-carry adder~\cite{cuccaro2004new} shown in Fig.~\ref{fig:algorithm_compilation}(a) adds two binary numbers $a + b$. 
Each majority (MAJ) block computes the \emph{carry} into the next position: $c_{i+1}=1$ exactly when at least two of the three bits are 1,~i.e.\ $c_{i+1}=\mathrm{MAJ}(a_i,b_i,c_i)$. 
The un-majority-and-add (UMA) blocks implement the inverse logic. The stored carry bit is erased, $a_i$ is restored, and the sum bit $s_i=a_i\oplus b_i\oplus c_i$ is written into the register of $b$.
We implement each Toffoli gate as a CC$Z$ gate, using three embedded $[[7, 1, 3]]$ codes, preceded and followed by a Hadamard on its target. A CNOT gate is similarly decomposed into a C$Z$. 
We compare our approach to an implementation of C$Z$ gates by means of code surgery, as detailed in App.~\ref{app:lattice_surgery}, and CC$Z$ gates by means of the CC$Z$ factory of Ref.~\cite{menon2026single}. 

Ising dynamics provides a near-term benchmark for digital quantum simulation~\cite{kim2023evidence}. 
We consider a six-spin ring, as illustrated in Fig.~\ref{fig:algorithm_compilation}(b). Each spin corresponds to one of the six logical qubits in a BB48 code. 
The ring is now driven periodically in time,~i.e. it is \emph{kicked}, with one period of the evolution given by
\begin{equation}
    U=
    \exp\!\left(-i\theta_h\sum_{j=0}^{5}X_j\right)
    \exp\!\left(-i\theta_J\sum_{j=0}^{5}Z_jZ_{j+1}\right),
\end{equation}
where $Z_6=Z_0$. 
The first layer couples neighboring spins through $ZZ$ interactions and the second layer rotates every spin about the $X$ axis. 
We choose $\theta_J=\pi/8$ and $\theta_h=\pi/16$.

Every $ZZ$ interaction with $\theta_J=\pi/8$ is equivalent to a CS$^\dagger$ gate and a T gate on each participating qubit, up to a global phase. 
Every spin participates in two $ZZ$ interactions, and T gates commute with the CS$^\dagger$ gates, so we can propagate the T gates through and combine them into one S gate per qubit. 
The $ZZ$-interaction layer requires six CS$^\dagger$ gates and six S gates. 
We compare our approach to an implementation of $ZZ$ interactions through $\ket{\mathrm{T}}$-state cultivation and consumption through surgery~\cite{sahay2026fold, williamson2026low}. 

The global $X$ rotation with $\theta_h=\pi/16$ requires one $\sqrt{\mathrm{T}}$ gate per qubit between two global Hadamard layers, which BB48 supports transversally. Our gate set on BB48 supports $\sqrt{\mathrm{T}}$ gates while the benchmark points require Clifford+T synthesis~\cite{ross2016optimal}. 
We choose the synthesis accuracy so that its accumulated error contribution remains below the other estimated circuit errors. This gives $38$ T gates per rotation at $p=10^{-3}$ and $64$ at $p=10^{-4}$. 

We estimate the performance savings for both logical algorithms implemented on the $[[48, 6, 6]]$ code using our approach and state-of-the-art protocols based on surgery. 
The total spacetime volume is given by the sum of all individual gate costs, with conditional corrections after the consumption included. 
We treat individual logical gate failures as rare and independent and therefore approximate the accumulated error by summing up the individual gate-error contributions. 
We count components of the logical circuit that differ in their implementation, namely all diagonal Clifford and non-Clifford gates. 
We exclude the cost and error contributions of additional Hadamard gates, idling logical data qubits during host state preparation, and additional rounds of syndrome extraction on the data-qubit register.

\section{Embeddings}\label{app:embedding_illustrations}

This appendix illustrates the embeddings used in Figs.~\ref{fig:overview}(b), \ref{fig:more_gates_and_codes}(b). 
We explicitly show the embedding diagrams for the $[[7, 1, 3]]$ color code, the $[[13, 1, 3]]$ surface code, and the $[[15, 1, 3]]$ color code in BB72 and BB48 below. 
Each panel labels the host data qubits by L$ij$ or R$ij$~\cite{bravyi2024high}. Grey dots mark host checks. The color of a data qubit indicates whether it belongs to a small-code copy or is prepared in $|0\rangle$, $|+\rangle$, a Bell pair, or a GHZ triple. The Bell state is $(|00\rangle+|11\rangle)/\sqrt{2}$. We distinguish the two GHZ preparations by
\begin{equation}
    \begin{aligned}
        |\mathrm{GHZ}_Z\rangle
        &= (|000\rangle+|111\rangle) / \sqrt{2},\\
        |\mathrm{GHZ}_X\rangle
        &= (|{+}{+}{+}\rangle+|{-}{-}{-}\rangle) / \sqrt{2}.
    \end{aligned}
\end{equation}

The accompanying small-code diagrams identify the host site assigned to each small-code qubit. We illustrate the extended logical operators for single embedded copies in the respective figures.

\begin{figure*}[!tb]
    \centering
    \includegraphics[width=0.91\linewidth]{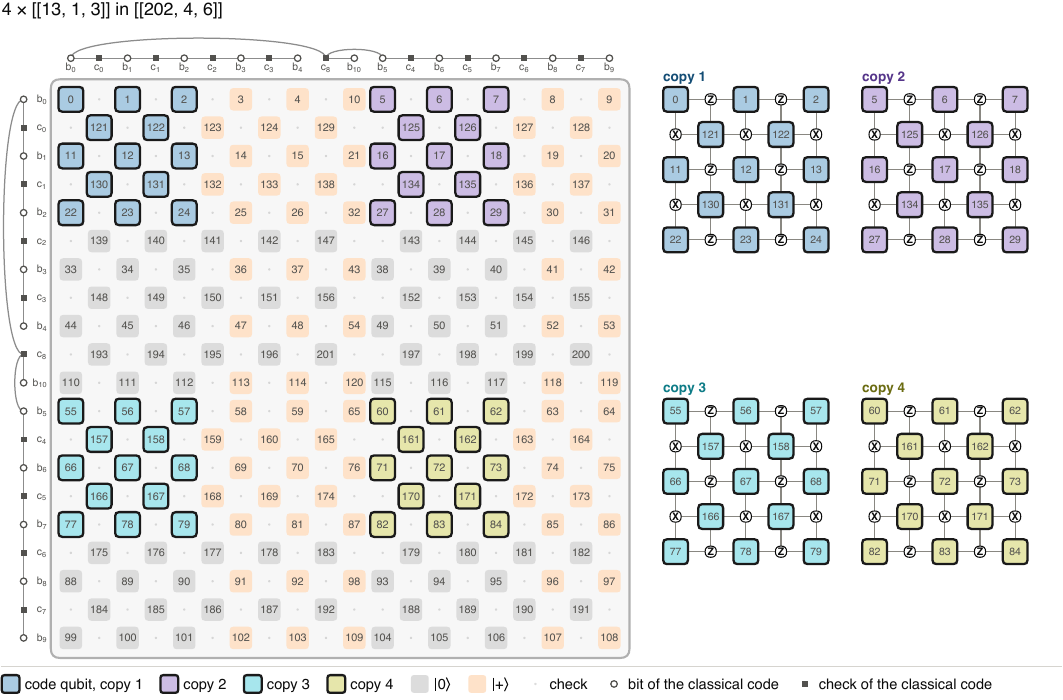}
    \caption{\justifying \textbf{Four $[[13,1,3]]$ surface-code copies in the hypergraph product code $[[202,4,6]]$.} This embedding prepares the T resources reported in Fig.~\ref{fig:more_gates_and_codes}(a). The host is the hypergraph product of the classical $[11,2,6]$ code with itself~\cite{tillich2014quantum}. The classical code consists of two five-bit repetition codes, with bits $b_0$--$b_4$ and checks $c_0$--$c_3$, and bits $b_5$--$b_9$ and checks $c_4$--$c_7$, joined by a check $c_8$ on $b_0$, $b_5$, and $b_{10}$. The embedding uses 52 small-code qubits, 75 qubits in $|+\rangle$, 75 in $|0\rangle$, and no Bell pairs. Each copy occupies a $5\times5$ patch of the lattice.}
    \label{fig:emb_hgp202_sc4}
\end{figure*}

\end{document}